\documentclass[useAMS,usenatbib,referee]{biom}
\def\bSig\mathbf{\Sigma}

\usepackage{amsmath,amssymb}
\usepackage{graphicx} 

\usepackage{xr}

\title[Causal Excursion Effects on Ordinal Outcomes in MRTs]{Estimating Marginal Causal Excursion Effects for Ordinal Outcomes in Mobile Health Micro-Randomized Trials}

\author
{
Jing Xu \\
Department of Statistics and Business Analytics,  United Arab Emirates University, Abu Dhabi, UAE\\
Centre for Biomedical Data Science, Duke-NUS Medical School, Singapore\\
\and
 Tianchen Qian \\
 Department of Statistics, University of California, Irvine, California, USA\\
\and
 Tanujit Chakraborty \\
 SAFIR, Sorbonne University, Abu Dhabi, UAE\\
Sorbonne Center for Artificial Intelligence (SCAI), Sorbonne University, Paris, France.\\
CIDSAI, NYUAD Research Institute, New York University Abu Dhabi, PO Box 129188, Abu Dhabi, UAE\\
Centre for Biomedical Data Science, Duke-NUS Medical School, Singapore\\
\and
  Saeed AL Dahmani \\
Department of Statistics and Business Analytics,  United Arab Emirates University, Abu Dhabi, UAE\\
 \and
  Adrian Aguilera$^{*}$ \\
  School of Social Welfare, University of California, Berkeley, California, USA\\
  Department of Psychiatry and Behavioral Sciences, University of California, San Francisco, California, USA\\
  $^{*}$PI, StayWell Study
\and
  Bibhas Chakraborty$^{**}$ \\
  Centre for Biomedical Data Science, Duke-NUS Medical School, Singapore\\
  Programme in Health Services Research and Population Health, Duke-NUS Medical School, Singapore\\
 Department of Statistics and Data Science, National University of Singapore, Singapore\\
  Department of Biostatistics and Bioinformatics, Duke University, Durham, NC, USA\\
  $^{**}$Corresponding author: bibhas.chakraborty@duke-nus.edu.sg \\
  }

\begin{document}


\date{{\it Received }. {\it Revised } .  {\it Accepted } .}



\pagerange{\pageref{firstpage}--\pageref{lastpage}} 
\volume{}
\pubyear{}
\artmonth{}


\doi{}


\label{firstpage}


\begin{abstract}
Mobile health interventions are increasingly delivered through mobile devices, and micro-randomized trials (MRTs) have become the standard design for developing and evaluating such interventions. Analysis of MRT data commonly focuses on estimating causal excursion effects (CEEs), which quantify proximal treatment effects and their modification by covariates. Existing methods for CEE estimation accommodate continuous, binary, and zero-inflated count outcomes but do not adequately address ordinal outcomes, which are prevalent in health research. Motivated by the Stay Well at Home (StayWell) study, an MRT evaluating text-message interventions to promote social distancing and mental well-being during the COVID-19 pandemic, we extend the CEE framework to ordinal outcomes. We propose a robust estimator, the Marginal Excursion Effect Estimator Using Machine Learning (EMEE-ML), that leverages machine-learning methods for nuisance parameter estimation in high-dimensional settings. We establish consistency and asymptotic normality of the proposed estimator and show that it retains robustness under nuisance-model misspecification. Simulation studies demonstrate favorable finite-sample performance across a range of realistic scenarios. Applying the method to the StayWell trial highlights the benefits of preserving the ordinal structure of mood ratings, avoiding information loss from dichotomization and yielding more informative assessments of intervention effectiveness. The proposed framework broadens the applicability of CEE analysis in MRTs and provides a practical tool for ordinal outcomes in mobile health research.
\end{abstract}

%



\maketitle


%

\section{Introduction}\label{Intro}

Mobile health (mHealth) delivers medical and public health interventions through mobile and wearable technologies \cite{Sasan_2015}. Just-in-time adaptive interventions (JITAIs) within mHealth aim to provide the right support at the right time and in the right context \cite{Intille_2004, Patrick_etal_2008}. To evaluate the proximal effects of JITAI components, micro-randomized trials (MRTs) repeatedly randomize participants to intervention options at a sequence of decision times \cite{Klasnja_etal_2015}.

Most MRT methodology targets causal excursion effects, which measure the impact of an intervention at a decision time on a subsequent proximal outcome. \cite{Liao_etal_2016} developed sample size formulae for MRTs, and \cite{Boruvka_etal_2018} introduced the weighted and centred least-squares (WCLS) estimator for continuous outcomes. The Flexible MRT (FlexiMRT) of \cite{Xu_etal_2023} allows new intervention categories to be introduced at prespecified stages, a feature motivated by DIAMANTE \cite{Aguilera_etal_2020} and Stay Well at Home (StayWell) \cite{Figueroa_etal_2021}, where intervention content evolved over time.

This work is motivated by the StayWell study, a text-messaging MRT designed to promote social distancing and support mental well-being during the COVID-19 pandemic \cite{Figueroa_etal_2021}. Participants rated their daily mood on an integer scale from 1 to 9. Existing excursion effect methods mainly handle continuous, binary, or count outcomes. Treating mood ratings as continuous assumes equal spacing between adjacent categories, which may not hold: a change from 1 to 3 need not equal a change from 7 to 9. Dichotomizing the outcome loses information and limits inference to a single threshold.

Ordinal outcomes are common in health and behavioral research, arising from rating scales, symptom severity measures, and patient-reported outcomes. Retaining their ordering can improve interpretability and efficiency, yet causal excursion effect methods for ordinal outcomes in MRTs remain underdeveloped. Recent extensions address binary outcomes \cite{qian2021}, sample size calculations for binary outcomes \cite{Cohn_etal_2022}, zero-inflated counts using generalized additive models \cite{Liu_etal_2024}, and robust estimation with machine-learning nuisance models for continuous, binary, and zero-inflated outcomes \cite{Cheng_etal_2024}. To our knowledge, no existing framework combines ordinal proximal outcomes with flexible machine-learning nuisance estimation.

We propose the Marginal Excursion Effect Estimator Using Machine Learning (EMEE-ML) for marginal causal excursion effects in MRTs with ordinal outcomes and multiple intervention categories. The estimator pairs robust estimating equations with flexible machine-learning nuisance estimation, which suits nonlinear relationships, interactions, and high-dimensional covariates, and it avoids the information loss of dichotomization. We establish global robustness, Neyman orthogonality, consistency under nuisance misspecification, and asymptotic normality. We evaluate the method through simulations and an application to StayWell.

Section \ref{lit} reviews literacy. Section \ref{proj} presents the proposed EMEE-ML method and its theory. Section \ref{appl} applies it to StayWell Phase--III study. Section \ref{sim} reports simulation studies. Section \ref{disc} concludes. Technical details are in Appendix and R code is available at \texttt{https://github.com/Kenny-Jing-Xu/EMEE-ML}.

\section{Literature Review}\label{lit}

\subsection{Micro-Randomized Trials}\label{mrt}

Micro-randomized trials (MRTs) are sequential randomized experiments that evaluate the proximal effects of intervention components in just-in-time adaptive interventions (JITAIs). At each decision time, an intervention option is randomly assigned according to a prespecified scheme, so repeated randomization allows investigators to assess how causal effects vary across individuals and over time.

Suppose there are $N$ participants, $T$ decision times per participant, and $M$ intervention categories. Let $I_{it}=1$ if participant $i$ is available for randomization at decision time $t$, and $I_{it}=0$ otherwise. Conditional on $I_{it}=1$, let $\boldsymbol A_{it}=(A_{i1t},\ldots,A_{iMt})^\top$ denote the assignment vector, in which exactly one category is selected. Assignment follows $\boldsymbol A_{it}\mid \boldsymbol H_{it} \sim \mathrm{Multinomial}\Bigl(1-\sum_{m=1}^{M} p_{imt},\, p_{i1t},\ldots,p_{iMt}\Bigr),$ where $p_{imt}=P(A_{imt}=1\mid \boldsymbol H_{it})$ is the randomization probability for category $m=1,\ldots,M$, and $p_{i0t}=1-\sum_{m=1}^{M} p_{imt}$ is the control probability. The history is $\boldsymbol H_{it}=\{\bar{\boldsymbol X}_{it},\bar{\boldsymbol A}_{i,t-1}\}$, where $\bar{\boldsymbol X}_{it}=(\boldsymbol X_{i0},\ldots,\boldsymbol X_{it})$, $\bar{\boldsymbol A}_{i,t-1}=(\boldsymbol A_{i1},\ldots,\boldsymbol A_{i,t-1})$, and $\boldsymbol X_{it}$ denotes contextual covariates collected between decision times $t-1$ and $t$. When $I_{it}=0$, assignment probabilities and indicators are set to zero.

Let $Y_{it}\in\{0,1,\ldots,K\}$ denote the ordinal proximal outcome, and define $Y_{itk}=1(Y_{it}=k)$ for $k=0,\ldots,K$, with $k=0$ as the reference level. For estimation, each observation is stored in long format as $\{I_{it},\boldsymbol X_{it},A_{i1t},\ldots,A_{iMt},Y_{it}\}$.

\subsection{Identification}\label{ident}

We first state the standard assumptions that allow causal excursion effects to be expressed as functionals of the observed data distribution.

\begin{assumption}\label{consistency}
\text{(Consistency).} For each decision time $t \le T$, $\boldsymbol X_t = \boldsymbol X_t(\bar{\boldsymbol A}_{t-1})$ and $Y_{t+1} = Y_{t+1}(\bar{\boldsymbol A}_t)$.
\end{assumption}

\begin{assumption}\label{positivity}
\text{(Positivity).} For any history $\boldsymbol h_t$ satisfying $\Pr(\boldsymbol H_t=\boldsymbol h_t, I_t=1)>0$, $\Pr(\boldsymbol A_t=\boldsymbol a_t \mid \boldsymbol H_t=\boldsymbol h_t, I_t=1) >0$ for all assignments $\boldsymbol a_t$. In MRTs, this holds by design through the prespecified randomization probabilities.
\end{assumption}

\begin{assumption}\label{ignorability}
\text{(Sequential Ignorability).} For each decision time $t \le T$,
$$
\boldsymbol A_t \perp\!\!\!\perp \left\{ Y_{t+1}(\bar{\boldsymbol a}_t), \ldots, Y_{T+1}(\bar{\boldsymbol a}_T) \right\} \mid \boldsymbol H_t, I_t=1.
$$
\end{assumption}

\subsection{Casual Effect}\label{casual}

Let $\boldsymbol S_t \subseteq \boldsymbol H_t$ denote moderators that allow treatment effects to vary across participants and contexts. For intervention category $m$, threshold $k \in \{1,\ldots,K\}$, decision time $t$, and link function $L(\cdot)$, Assumptions~\ref{consistency}--\ref{ignorability} identify the causal effect in (\ref{cee}) as
\begin{align} \beta_{mk}(\boldsymbol S_t) =&\, L\Bigl\{ E\bigl[ E\{I(Y_t\ge k)\mid \boldsymbol H_t,A_{mt}=1\} \mid \boldsymbol S_t,I_t=1 \bigr] \Bigr\} \nonumber\\ &- L\Bigl\{ E\bigl[ E\{I(Y_t\ge k)\mid \boldsymbol H_t,\boldsymbol A_t=\boldsymbol0\} \mid \boldsymbol S_t,I_t=1 \bigr] \Bigr\}. \label{id-cee} \end{align}
The estimand contrasts $P(Y_t\ge k)$ under category $m$ with its value under control ($\boldsymbol A_t=\boldsymbol 0$). Working with cumulative probabilities preserves the ordinal structure without dichotomizing or assuming equal spacing.

This generalizes existing estimands. \cite{Boruvka_etal_2018} used an identity link for continuous outcomes, while \cite{qian2021} and \cite{Liu_etal_2024} used a log link for binary and zero-inflated count outcomes. We also use the log link, giving a log-relative risk for $P(Y_t \ge k)$. Existing MRT excursion-effect frameworks mostly compare one intervention with no intervention, whereas our framework accommodates multiple intervention categories, as in StayWell, where several message categories were delivered across phases.
 
\subsection{StayWell Study: Phase III}\label{staywell}

The \textit{Stay Well at Home: A Text-Messaging Study to Improve Mood and Help Cope With Social Distancing} (StayWell) study was a 60-day text-messaging intervention supporting mental well-being during the COVID-19 pandemic. Participants were U.S. adults who spoke English or Spanish and wanted to improve their mental health. Participants were allocated equally to three arms: Adaptive, in which message content and timing were personalized by a reinforcement learning algorithm; Random, in which messages were randomly assigned; and Control, in which no messages were delivered. Because repeated randomization occurred only in the Random Arm, we analyze that arm.

The primary objective was to determine whether message effectiveness varied by participant characteristics and delivery context, including age, gender, baseline Patient Health Questionnaire (PHQ) score, and message timing. These questions bear directly on personalizing JITAIs.

The Random Arm included 373 participants aged 18 years and older (mean age 38.07 years, SD = 10.60; 83.11\% female; 95.71\% English speakers). Baseline variables included education, employment, ethnicity, PHQ and Generalized Anxiety Disorder (GAD) scores, stress frequency, health status, and unmet basic needs.  Table~\ref{tab:baseline} of the Supplementary Material summarizes these characteristics.

Over the 60-day period ( Figure~\ref{MRT_StayWellPh3}, also plotted by \cite{Figueroa_etal_2026}), assignment followed a factorial design of message content (M) and timing (T). Content had seven categories: no message (control), accumulating positives (AP), building mastery (BM), distress tolerance (DT), helpful thinking (HT), PLEASE skills (PS; Physical, Eating, Avoiding Mood Altering Drugs, Balanced Sleep, Exercise, and Achieve Mastery), and interpersonal effectiveness (IE). Timing had three windows: 9:00 am--12:00 pm, 12:00 pm--3:00 pm, and 3:00 pm--6:00 pm. Three hours after delivery, participants rated their mood from 1 to 9, with higher values indicating more positive mood. This rating is the proximal outcome.

Because mood ratings are naturally ordinal, treating them as continuous assumes equal spacing between adjacent values, which may not hold for self-reported mood. We therefore grouped ratings into three ordered levels: 0 for ratings 1--6, 1 for rating 7, and 2 for ratings 8--9. These cutoffs are broadly consistent with thresholds used by \cite{Aguilera_etal_2015} and retain more information than a binary formulation.

Earlier StayWell analyses used excursion-effect methods for continuous outcomes and found several significant effects \cite{Arevalo_etal_2024,Figueroa_etal_2026}, but did not account for the ordinal nature of the ratings. Our methodology models the ordinal outcome directly, offering a more faithful representation of the mood scale.

\section{Machine Learning Estimation of Causal Excursion Effects with High-Dimensional Nuisance Functions and Multiple Intervention Categories}\label{proj}

We develop the Marginal Excursion Effect Estimator Using Machine Learning (EMEE-ML) for ordinal outcomes. The framework accommodates multiple intervention categories and flexible machine-learning estimation of high-dimensional nuisance functions.

Let $Y_t \in \{0,1,\ldots,K\}$ be the ordinal proximal outcome, and define the cumulative indicators $Y_{kt}=I(Y_t\ge k)$ for $k=1,\ldots,K$. Let $\boldsymbol S_t \subseteq \boldsymbol H_t$ be the moderators that allow effects to vary across individuals and contexts. For intervention category $m=1,\ldots,M$, the marginal causal excursion effect uses a log link:
\begin{equation}\label{cee}
\beta_{mk}(t,\boldsymbol S_t) = \log \frac{ E\!\left[ E(Y_{kt}\mid \boldsymbol H_t,A_{mt}=1) \mid \boldsymbol S_t,I_t=1 \right] }{ E\!\left[ E(Y_{kt}\mid \boldsymbol H_t,\boldsymbol A_t=\boldsymbol 0) \mid \boldsymbol S_t,I_t=1 \right] },
\end{equation}
where $\boldsymbol A_t=\boldsymbol 0$ denotes the control category. We parameterize this effect as
\begin{equation}\label{effectmodel}
\beta_{mk}(t,\boldsymbol S_t) = \boldsymbol f_{0mt}(\boldsymbol S_t)^\top \boldsymbol\beta_{0m} + \boldsymbol f_{1mt}(\boldsymbol S_t)^\top \boldsymbol\beta_{1m}(t),
\end{equation}
with prespecified basis functions $\boldsymbol f_{0mt}$ and $\boldsymbol f_{1mt}$. Here $\boldsymbol\beta_{0m}$ is the time-invariant component, and $\boldsymbol\beta_{1m}(t)$ captures temporal variation, which may be modelled nonparametrically following Yu and Qian \cite{Yu_Qian_2025}.

Combining (\ref{cee}) and (\ref{effectmodel}) gives the conditional mean model
\begin{align}\label{meanmodel}
&E\!\left[ E(Y_{kt}\mid \boldsymbol H_t,\boldsymbol A_t) \mid \boldsymbol S_t,I_t=1 \right] \nonumber\\
&= E\!\left[ E(Y_{kt}\mid \boldsymbol H_t,\boldsymbol A_t=\boldsymbol 0) \mid \boldsymbol S_t,I_t=1 \right]
\exp \left\{ \sum_{m=1}^{M} A_{mt} \left[ \boldsymbol f_{0mt}(\boldsymbol S_t)^\top \boldsymbol\beta_{0m} + \boldsymbol f_{1mt}(\boldsymbol S_t)^\top \boldsymbol\beta_{1m}(t) \right] \right\}.
\end{align}
The log link keeps fitted values non-negative and gives $\exp\{\beta_{mk}(t,\boldsymbol S_t)\}$ a relative-risk interpretation for exceeding threshold $k$ under category $m$ versus control. A logit link would bound fitted probabilities too, but odds ratios can exaggerate effects when outcomes are common \cite{Blizzard_Hosmer_2006}, so we use the log link throughout.

\subsection{Stabilized Inverse Probability Weighting}\label{Wt}

Let $P_{mt}(A_{mt}\mid \boldsymbol H_t)=P(A_{mt}=1\mid \boldsymbol H_t)$ be the randomization probability set by the study design, and let $\tilde P_{mt}(A_{mt}\mid \boldsymbol S_t)=P(A_{mt}=1\mid \boldsymbol S_t)$ be the stabilization probability based on the moderators. The stabilized weight is
\begin{equation}\label{weight}
W_t = \prod_{m=1}^{M} \left[ \frac{ \tilde P_{mt}(A_{mt}\mid \boldsymbol S_t) }{ P_{mt}(A_{mt}\mid \boldsymbol H_t) } \right]^{A_{mt}} \left[ \frac{ 1-\sum_{m=1}^{M} \tilde P_{mt}(A_{mt}\mid \boldsymbol S_t) }{ 1-\sum_{m=1}^{M} P_{mt}(A_{mt}\mid \boldsymbol H_t) } \right]^{1-\sum_{m=1}^{M}A_{mt}}.
\end{equation}
The weight corrects for an assignment mechanism that may depend on $\boldsymbol H_t$, which is common in adaptive designs, so the estimated effects are interpretable at the population level. The numerator $\tilde P_{mt}$ stabilizes the weights and limits the variability caused by extreme values. The weight reduces to a simpler form when randomization probabilities are constant, and it applies equally when they evolve with accumulated history. It enters the estimating equations in the next subsection.

\subsection{EMEE Method}\label{emee}

We first review the Excursion Marginal Effect Estimator (EMEE) of Qian \textit{et al.}~\cite{qian2021}, extended here to ordinal outcomes and multiple intervention categories. Let $Y_{kt}=I(Y_t\ge k)$ for $k=1,\ldots,K$. The working conditional mean model is
\begin{align}\label{workingmodel}
&E\!\left[ E(Y_{kt}\mid \boldsymbol H_t,\boldsymbol A_t) \mid \boldsymbol S_t,I_t=1 \right] \nonumber\\
&= \exp \left\{ \sum_{k=1}^{K} I_t^k \boldsymbol g_k(\boldsymbol H_t)^\top \boldsymbol\alpha_k + \sum_{m=1}^{M} A_{mt} \left[ \boldsymbol f_{0mt}(\boldsymbol S_t)^\top \boldsymbol\beta_{0m} + \boldsymbol f_{1mt}(\boldsymbol S_t)^\top \boldsymbol\beta_{1m}(t) \right] \right\},
\end{align}
where $\boldsymbol\alpha=(\boldsymbol\alpha_1^\top,\ldots,\boldsymbol\alpha_K^\top)^\top$ is the nuisance parameter, $I_t^k$ indicates whether level $k$ is observed at time $t$, and the first term models the expected outcome under control.

Let $\boldsymbol\theta=(\boldsymbol\alpha^\top,\boldsymbol\beta^\top)^\top$, with $\boldsymbol\beta=(\boldsymbol\beta_0^\top,\boldsymbol\beta_1(t)^\top)^\top$. The EMEE solves $\mathbb P_N \sum_{t=1}^{T} \boldsymbol U(\boldsymbol H_t;\boldsymbol\theta) = 0$, where
\begin{align}
\boldsymbol U(\boldsymbol H_t;\boldsymbol\theta)
&= \sum_{k=1}^{K} I_tW_t \exp \left( -\sum_{m=1}^{M} A_{mt} \boldsymbol f_{mt}^\top \boldsymbol\beta_m \right) \nonumber\\
&\quad \times \left[ Y_{kt} - \exp \left\{ \sum_{k=1}^{K} I_t^k \boldsymbol g_{kt}^\top \boldsymbol\alpha_k + \sum_{m=1}^{M} A_{mt} \boldsymbol f_{mt}^\top \boldsymbol\beta_m \right\} \right] \nonumber\\
&\quad \times \begin{bmatrix} I_t^1\boldsymbol g_{1t}\\ \vdots\\ I_t^K\boldsymbol g_{Kt}\\ (A_{1t}-\tilde p_{1t})\boldsymbol f_{1t}\\ \vdots\\ (A_{Mt}-\tilde p_{Mt})\boldsymbol f_{Mt} \end{bmatrix}_{(\sum_{k=1}^{K} q_k + \sum_{m=1}^{M} p_m) \times 1},
\label{ee}
\end{align}
with $\boldsymbol f_{mt}=[\boldsymbol f_{0mt}(\boldsymbol S_t)^\top,\boldsymbol f_{1mt}(\boldsymbol S_t)^\top]^\top$, $\boldsymbol g_{kt}=\boldsymbol g_k(\boldsymbol H_t)$, $p_{mt}=P_{mt}(A_{mt}\mid\boldsymbol H_t)$, $\tilde p_{mt}=\tilde P_{mt}(A_{mt}\mid\boldsymbol S_t)$, and $W_t$ as in Section~\ref{Wt}. The dimensions $q_k$ and $p_m$ are those of $\boldsymbol\alpha_k$ and $\boldsymbol\beta_m$.

The bracketed term is the residual from the working model. Centring the treatment indicators by $\tilde p_{mt}$ improves efficiency, and $W_t$ corrects for history-dependent randomization. In practice, $W_t$ is built from the estimated probabilities, and the joint system is solved numerically, for example by Newton–Raphson. A limitation is that the nuisance component relies on parametric models, which are hard to specify correctly when $\boldsymbol H_t$ is high-dimensional and contains nonlinear effects and interactions. This motivates the machine-learning nuisance estimation introduced next.

\subsection{Proposed Robust Estimator}\label{re}

Let $\boldsymbol\theta=(\boldsymbol\mu,\boldsymbol\beta)^{\top}$, where $\boldsymbol\beta$ contains the excursion effect parameters and $\boldsymbol\mu$ the nuisance functions. The target $\boldsymbol\beta_0$ solves $E\left[ \sum_{t=1}^{T} \boldsymbol U(\boldsymbol H_t;\boldsymbol\mu,\boldsymbol\beta_0) \right] = \boldsymbol 0$, where
\begin{equation} \label{est_eqn_beta_robust}
\boldsymbol U(\boldsymbol H_t;\boldsymbol\mu,\boldsymbol\beta) = \sum_{k=1}^{K} I_tW_t \left(U_{kt}-h_{kt}\right)
\begin{bmatrix} (A_{1t}-\tilde p_{1t})\boldsymbol f_{1t}\\ \vdots\\ (A_{Mt}-\tilde p_{Mt})\boldsymbol f_{Mt} \end{bmatrix}.
\end{equation}
Here $W_t$ is the stabilized weight defined in Section~\ref{Wt}. The transformed outcome $U_{kt} = Y_{kt} \exp\left\{ -\sum_{m=1}^{M} A_{mt}\boldsymbol f_{mt}^{\top}\boldsymbol\beta_m \right\}$ removes the multiplicative treatment effect. The augmentation term $h_{kt} = \mu_{0kt} \bigl(1-\sum_{m=1}^{M}\tilde p_{mt}\bigr) + \sum_{m=1}^{M} \mu_{mkt} e^{-\boldsymbol f_{mt}^{\top}\boldsymbol\beta_m} \tilde p_{mt}$ is the conditional expectation of $U_{kt}$ under the stabilized treatment distribution, with $\mu_{0kt} = E(Y_{kt}\mid \boldsymbol H_t,\boldsymbol A_t=\boldsymbol 0)$ and $\mu_{mkt} = E(Y_{kt}\mid \boldsymbol H_t,A_{mt}=1)$.

The nuisance functions $\mu_{mkt}$ can be estimated by parametric models (GLM), generalized additive models (GAM), or machine learning methods such as Lasso or Elastic-Net (GLMNET). We focus on two machine-learning approaches that accommodate nonlinear relationships and high-dimensional covariates: Bayesian additive regression trees (BART; \cite{Chipman_etal_2010},  Appendix C) and multivariate adaptive regression splines (MARS; \cite{Friedman_1991},  Appendix D). Cheng et al. \cite{Cheng_etal_2024} used MARS for high-dimensional outcome nuisance models, but MARS captures complex interactions less flexibly than tree-based methods. BART models interactions flexibly and yields posterior distributions, at the cost of higher computation and reduced interpretability.

The estimating equation remains unbiased when the randomization probabilities are correctly specified, even when the nuisance models are fitted by flexible machine learning ( Appendix B). The augmentation term $h_{kt}$ can improve efficiency by using prognostic covariates, and $W_t$ limits variability from the assignment mechanism. The estimator therefore retains the interpretability of EMEE while accommodating modern machine-learning nuisance models.

\subsection{Theoretical Properties}\label{additional}

Throughout this section, the causal excursion-effect model in Equation~(\ref{cee}) is assumed correctly specified.

\begin{assumption}\label{a_b_compact}
$(\boldsymbol{\mu},\boldsymbol{\beta})\in\boldsymbol{\Theta}$, where $\boldsymbol{\Theta}$ is a compact subset of a Euclidean space, and there exists a unique $\tilde{\boldsymbol{\beta}}\in\boldsymbol{\Theta}$ satisfying $E\left\{ \sum_{t=1}^{T} U(\boldsymbol H_t;\boldsymbol{\mu}, \tilde{\boldsymbol{\beta}}) \right\}=0$ for every admissible nuisance function $\boldsymbol{\mu}$.
\end{assumption}

\begin{assumption}\label{g_f_bound}
$\boldsymbol f_{0mt}(\boldsymbol S_t)$ and $\boldsymbol f_{1mt}(\boldsymbol S_t)$ are bounded for all $t$ and $m$.
\end{assumption}

\begin{assumption}\label{Pmt}
The randomization probabilities $P(A_{mt}\mid \boldsymbol H_{t})$ are known.
\end{assumption}

The proof of Theorem~\ref{theo1} is given in  Appendix B.

\begin{theorem}\label{theo1}
Suppose (\ref{cee}) and Assumptions~\ref{consistency}--\ref{Pmt} hold, and let $\boldsymbol\beta_0$ be the value generated by the data-generating process. Define the participant-level estimating equation $\mathcal{\boldsymbol U}_i(\boldsymbol\mu, \boldsymbol\beta)=\sum_{t=1}^T \boldsymbol U\left(\boldsymbol H_{i t} ; \boldsymbol\mu, \boldsymbol\beta\right)$, with $\boldsymbol U$ as in Equation~(\ref{est_eqn_beta_robust}). Then:
\begin{enumerate}
    \item \textbf{Unbiasedness:} for every admissible square-integrable $\boldsymbol\mu$, $E\left\{\mathcal{\boldsymbol U}_i\left(\boldsymbol\mu, \boldsymbol\beta_0\right)\right\}=0$. The root $\boldsymbol\beta_0$ therefore does not depend on the nuisance model, provided Equation~(\ref{cee}) is correct.
    \item \textbf{Neyman orthogonality:} for any square-integrable perturbation $\delta$ and $\mu_{\varepsilon}=\mu+\varepsilon \delta$, $\left.\frac{\partial}{\partial \varepsilon} E\left\{\mathcal{\boldsymbol U}_i\left(\boldsymbol\mu_{\varepsilon}, \boldsymbol\beta_0\right)\right\}\right|_{\varepsilon=0}=0$.
    \item \textbf{Asymptotic normality:} let $\hat{\boldsymbol\beta}$ solve $\mathbb{P}_N \mathcal{\boldsymbol U}_i\left(\hat{\boldsymbol\mu}, \boldsymbol\beta\right)=0$. Then $\hat{\boldsymbol\beta}$ is consistent, and under standard moment and invertibility conditions, $\sqrt{N}(\hat{\boldsymbol\beta} - \boldsymbol\beta_0) \xrightarrow{d} \mathcal{N}(\boldsymbol 0, \boldsymbol\Sigma_{\boldsymbol\beta})$, where
\begin{align*}
\boldsymbol\Sigma_{\boldsymbol\beta} &= \left\lbrace E \left[ \dot{\mathcal{\boldsymbol U}}_{i\boldsymbol\beta}(\boldsymbol\mu, \boldsymbol\beta) \right] \right\rbrace^{-1}
\left\lbrace E \left[ \mathcal{\boldsymbol U}_i(\boldsymbol\mu, \boldsymbol\beta) \mathcal{\boldsymbol U}_i(\boldsymbol\mu, \boldsymbol\beta)^{\top} \right] \right\rbrace
\left\lbrace E \left[\dot{\mathcal{\boldsymbol U}}_{i\boldsymbol\beta}(\boldsymbol\mu, \boldsymbol\beta) \right]^{\top}\right\rbrace^{-1}.
\end{align*}
The sandwich estimator replaces each expectation with its empirical counterpart evaluated at $(\hat{\boldsymbol\mu}, \hat{\boldsymbol\beta})$, where $\dot{\mathcal{\boldsymbol U}}_{i\boldsymbol\beta}$ is the derivative of $\mathcal{\boldsymbol U}_i$ with respect to $\boldsymbol\beta$.
\end{enumerate}
\end{theorem}

Unbiasedness means identification does not depend on the nuisance model. Neyman orthogonality means first-order errors in the nuisance estimator do not bias $\boldsymbol\beta_0$, which justifies flexible machine-learning nuisance estimation (e.g., BART, MARS, Lasso, Elastic-Net). Asymptotic normality supports Wald-type intervals and tests via the sandwich estimator.

\begin{corollary}\label{cor1}
Suppose Assumptions~\ref{consistency}--\ref{Pmt} hold and that $\left\|\widehat{\mu}-\mu^{\dagger}\right\|_{2, P} \xrightarrow{p} 0$ for some deterministic square-integrable $\mu^{\dagger}$. Suppose also that $\sup_{\boldsymbol\beta \in \Theta}\left\|\mathbb{P}_N \mathcal{U}_i(\widehat{\mu}, \boldsymbol\beta)-E\left\{\mathcal{U}_i\left(\mu^{\dagger}, \boldsymbol\beta\right)\right\}\right\| \xrightarrow{p} 0$, and that $\boldsymbol\beta_0$ is the unique population root. Then any solution $\widehat{\boldsymbol\beta}$ of $\mathbb{P}_N \mathcal{U}_i(\widehat{\mu}, \boldsymbol\beta)=0$ satisfies $\widehat{\boldsymbol\beta} \xrightarrow{p} \boldsymbol\beta_0$. The limit $\mu^{\dagger}$ need not equal the true nuisance function $\mu_0$.
\end{corollary}

\begin{remark}\label{treat_model}
Consistency requires correct specification of Equation~(\ref{cee}). Nuisance misspecification does not affect identification of $\boldsymbol\beta_0$, but misspecifying the treatment-effect model may bias estimation.
\end{remark}

\begin{remark}
The framework can be combined with participant-level cross-fitting \citep{Cheng_etal_2024} when highly adaptive learners are used for nuisance estimation. Cross-fitting limits overfitting while preserving the asymptotic properties in Theorem~\ref{theo1}.
\end{remark}

\section{Application}\label{appl} 

We apply the proposed methodology to the Phase-III StayWell MRT to assess how intervention messages affect subsequent mood while preserving the ordinal outcome. We also examine whether modelling mood as ordinal improves sensitivity to causal effects relative to continuous and binary formulations.

\subsection{Outcome Construction}

\begin{figure}
\begin{center}
\begin{tabular}{c}
 \includegraphics[height=7cm, width=12cm]{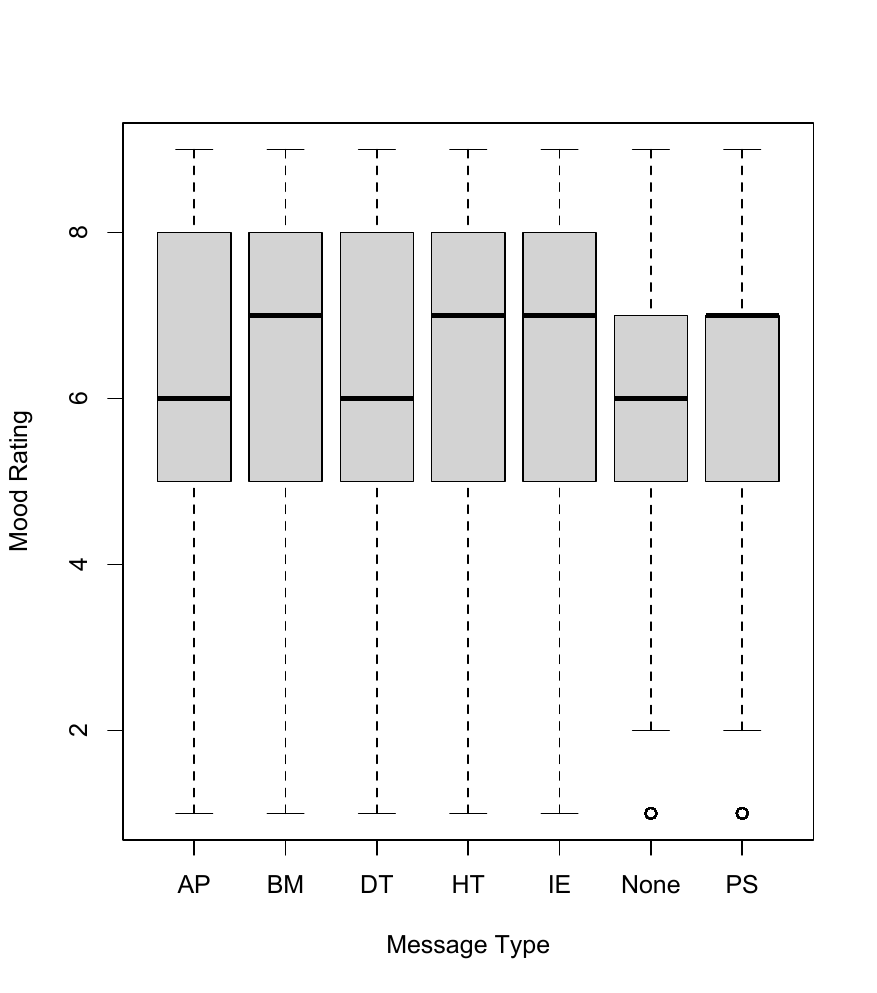}\\
\includegraphics[height=7cm, width=12cm]{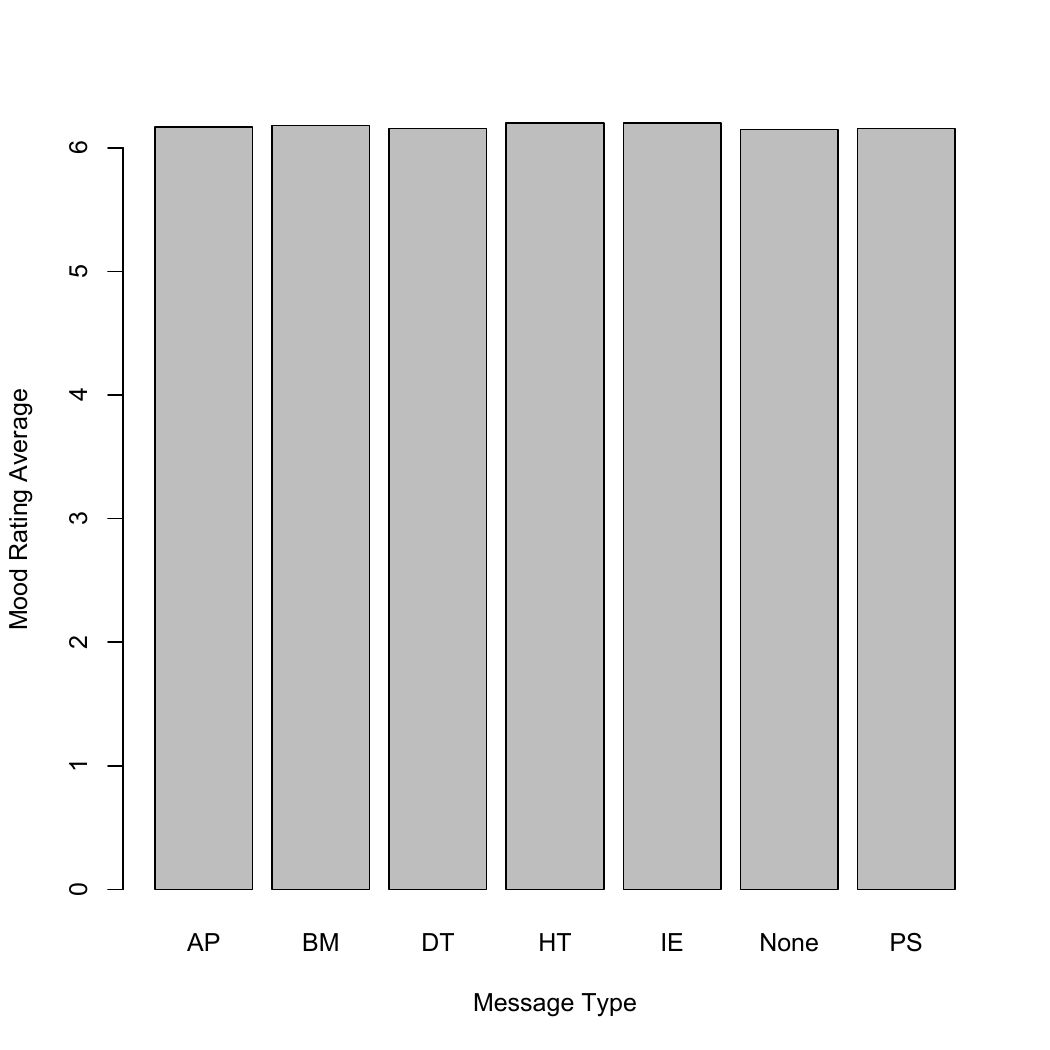}
\end{tabular}
\end{center}
\caption{None,  Accumulating Positives (AP), Building Mastery (BM), Distress Tolerance (DT), Helpful Thinking (HT), PLEASE Skills (PS), Interpersonal Effectiveness (IE)}
\label{Boxplot_Mood_Message}
\end{figure}

We constructed a three-level ordinal outcome ($K=2$) from the nine-point mood rating: $Y=0$ for ratings 1--6, $Y=1$ for rating 7, and $Y=2$ for ratings 8--9. The cut points at 7 and 8 approximate the sample median and third quartile, which yields well-balanced categories. As Figure~\ref{Boxplot_Mood_Message} shows, most intervention categories have a median rating of 7 and an upper quartile of 8, while the control condition tends to be lower. The bar chart shows no clear difference in mean ratings across intervention categories, so the cut points mainly separate below-average, typical, and elevated mood.

\subsection{Study Design and Analysis Specification}

The Phase-III StayWell MRT enrolled $N=373$ participants, observed daily for 60 days, for 22,380 planned participant-days. We assume full availability ($\tau_t=100\%$, $t=1,\ldots,60$), but participants may still fail to respond. In practice, 16,100 proximal outcomes were observed (71.9\% of planned measurements), and 6,280 were missing. All analyses use complete cases.

At each decision point, participants were randomized with equal probability to seven message categories: a control condition and six intervention types. The observed allocation proportions closely matched the intended probability of $1/7$: 0.145 (control), 0.140 (AP), 0.144 (BM), 0.138 (HT), 0.146 (DT), 0.144 (PS), and 0.143 (IE). This confirms successful implementation of the design.

The WCLS analysis uses moderators $\boldsymbol S_t$ consisting of an intercept, Health Status, and Time Window, and a history $\boldsymbol H_t$ that also includes Basic Needs and Day. For EMEE and EMEE-ML, we consider two nuisance models. Model M1 uses the WCLS history variables, and Model M2 adds Age, Gender, Language, Education, Employment, and Ethnicity.

\subsection{Primary Findings}

Table~\ref{Table: T1} reports the WCLS, EMEE, and EMEE-MARS estimates. Under WCLS, treating the outcome as continuous, BM and IE messages sent in the morning significantly improve mood ($p<0.05$) among participants with poor or fair health, consistent with \cite{Figueroa_etal_2026}. Mood is significantly lower for AP and PS messages sent in the late afternoon (3--6 pm), and for BM and IE messages among participants with good or better health.

Under EMEE with cut points at 7 and 8, AP and DT messages significantly increase mood in the morning among participants with poor or fair health. AP and IE messages show significantly lower effects in the early afternoon (12--3 pm), and IE shows a marginally significant lower effect in the late afternoon ($p=0.05$). EMEE-MARS gives highly similar results. Models M1 and M2 yield similar estimates under both EMEE and EMEE-MARS, which is consistent with the robustness property in Section~\ref{additional}, though this empirical agreement is not a formal check of that property.

On the 1--9 mood scale, WCLS estimates that AP messages sent in the morning increase mood by 0.278 points over no message among participants with poor or fair health, and the early-afternoon effect is 0.081 points smaller. Under EMEE-MARS M1, the corresponding AP effect is a 0.251 increase in the log relative risk of a rating of at least 7 or 8, reduced by 0.164 in the early afternoon.

\begin{table}[h]
\centering
\caption{
Causal Effect of Text Messages on Mood Rating estimation under the WCLS, EMEE and EMEE-ML methods with ordinal outcome cut points at 7 and 8, where
AP=Accumulating Positives, BM=Building Matery, DT=Distress Tolerance, HT=Helpful Thinking, IE=Interpersonal Effectiveness, PS=PLEASE Skills,
C1=Morning sent to poor/fair health, C2=Time(12-15pm), C3=Time(15-18pm), C4=Health(Good or better)
}
\label{Table: T1}
\scriptsize
\begin{tabular}{rllrrrrrrrrrrrrrrr}
   \hline
 Message               & Context                                       & Est      & SE     & P       & Est     & SE     & P       & Est      & SE      & P       & Est     & SE     & P & Est     & SE     & P  \\ 
 ~ &  & \multicolumn{3}{c}{WCLS} & \multicolumn{3}{c}{EMEE M1} & \multicolumn{3}{c}{EMEE M2}  & \multicolumn{3}{c}{EMEE-MARS M1} & \multicolumn{3}{c}{EMEE-MARS M2} \\
  \hline		
     AP & C1 & 0.278 & 0.146 & 0.058 & 0.252 & 0.095 & 0.008 & 0.240 & 0.095 & 0.011 & 0.251 & 0.092 & 0.007 & 0.236 & 0.092 & 0.010 \\ 
        ~ & C2 & -0.081 & 0.129 & 0.532 & -0.166 & 0.080 & 0.038 & -0.162 & 0.079 & 0.040 & -0.164 & 0.079 & 0.038 & -0.170 & 0.078 & 0.030 \\
        ~ & C3 & -0.287 & 0.138 & 0.037 & -0.244 & 0.079 & 0.002 & -0.248 & 0.078 & 0.001 & -0.244 & 0.079 & 0.002 & -0.247 & 0.078 & 0.002 \\ 
        ~ & C4 & -0.178 & 0.134 & 0.186 & -0.097 & 0.089 & 0.275 & -0.090 & 0.089 & 0.311 & -0.094 & 0.088 & 0.285 & -0.081 & 0.088 & 0.356 \\ 
        BM & C1 & 0.383 & 0.141 & 0.006 & 0.250 & 0.092 & 0.006 & 0.236 & 0.090 & 0.009 & 0.251 & 0.092 & 0.006 & 0.232 & 0.091 & 0.011 \\ 
        ~ & C2 & -0.084 & 0.129 & 0.512 & -0.119 & 0.080 & 0.137 & -0.111 & 0.079 & 0.160 & -0.119 & 0.080 & 0.139 & -0.108 & 0.079 & 0.174 \\
        ~ & C3 & -0.083 & 0.134 & 0.533 & -0.034 & 0.073 & 0.644 & -0.029 & 0.074 & 0.697 & -0.034 & 0.078 & 0.668 & -0.035 & 0.077 & 0.655 \\ 
        ~ & C4 & -0.394 & 0.137 & 0.004 & -0.224 & 0.084 & 0.008 & -0.219 & 0.083 & 0.009 & -0.224 & 0.086 & 0.009 & -0.217 & 0.085 & 0.011 \\ 
        DT & C1 & 0.232 & 0.137 & 0.089 & 0.210 & 0.096 & 0.028 & 0.204 & 0.096 & 0.033 & 0.210 & 0.094 & 0.026 & 0.196 & 0.093 & 0.036 \\ 
        ~ & C2 & -0.013 & 0.132 & 0.922 & -0.126 & 0.081 & 0.122 & -0.124 & 0.079 & 0.114 & -0.124 & 0.080 & 0.118 & -0.128 & 0.079 & 0.104 \\ 
        ~ & C3 & -0.187 & 0.140 & 0.182 & -0.146 & 0.083 & 0.078 & -0.156 & 0.082 & 0.056 & -0.145 & 0.078 & 0.063 & -0.150 & 0.077 & 0.051 \\ 
        ~ & C4 & -0.196 & 0.132 & 0.137 & -0.118 & 0.085 & 0.167 & -0.116 & 0.086 & 0.175 & -0.118 & 0.086 & 0.172 & -0.105 & 0.086 & 0.223 \\ 
        HT & C1 & 0.176 & 0.142 & 0.216 & 0.135 & 0.096 & 0.161 & 0.133 & 0.096 & 0.165 & 0.136 & 0.096 & 0.156 & 0.123 & 0.095 & 0.195 \\ 
        ~ & C2 & 0.040 & 0.126 & 0.749 & -0.032 & 0.076 & 0.671 & -0.031 & 0.075 & 0.686 & -0.035 & 0.078 & 0.656 & -0.034 & 0.077 & 0.657 \\ 
        ~ & C3 & -0.143 & 0.136 & 0.294 & -0.135 & 0.077 & 0.078 & -0.143 & 0.077 & 0.064 & -0.137 & 0.079 & 0.081 & -0.141 & 0.078 & 0.069 \\ 
        ~ & C4 & -0.125 & 0.135 & 0.352 & -0.041 & 0.090 & 0.653 & -0.039 & 0.090 & 0.661 & -0.041 & 0.089 & 0.645 & -0.023 & 0.089 & 0.800 \\ 
        IE & C1 & 0.408 & 0.145 & 0.005 & 0.299 & 0.095 & 0.002 & 0.294 & 0.094 & 0.002 & 0.300 & 0.090 & 0.001 & 0.288 & 0.090 & 0.001 \\ 
        ~ & C2 & -0.126 & 0.127 & 0.322 & -0.206 & 0.077 & 0.008 & -0.196 & 0.077 & 0.012 & -0.208 & 0.079 & 0.009 & -0.207 & 0.078 & 0.008 \\ 
        ~ & C3 & -0.209 & 0.134 & 0.120 & -0.147 & 0.075 & 0.050 & -0.143 & 0.074 & 0.054 & -0.148 & 0.076 & 0.054 & -0.151 & 0.076 & 0.045 \\ 
        ~ & C4 & -0.345 & 0.134 & 0.010 & -0.187 & 0.087 & 0.032 & -0.195 & 0.087 & 0.025 & -0.184 & 0.085 & 0.030 & -0.178 & 0.085 & 0.036 \\ 
        PS & C1 & 0.155 & 0.131 & 0.238 & 0.103 & 0.090 & 0.253 & 0.096 & 0.090 & 0.285 & 0.102 & 0.095 & 0.279 & 0.096 & 0.094 & 0.306 \\ 
        ~ & C2 & -0.082 & 0.127 & 0.515 & -0.130 & 0.079 & 0.101 & -0.126 & 0.079 & 0.108 & -0.132 & 0.078 & 0.092 & -0.141 & 0.078 & 0.069 \\ 
        ~ & C3 & -0.286 & 0.135 & 0.034 & -0.134 & 0.078 & 0.086 & -0.130 & 0.078 & 0.097 & -0.133 & 0.079 & 0.091 & -0.138 & 0.078 & 0.076 \\ 
        ~ & C4 & -0.050 & 0.122 & 0.679 & -0.014 & 0.083 & 0.861 & -0.018 & 0.083 & 0.825 & -0.013 & 0.088 & 0.886 & -0.004 & 0.087 & 0.962 \\ 
     \hline
\end{tabular}
\end{table}

\subsection{Comparison of Machine-Learning Nuisance Models}


EMEE-BART gave estimates qualitatively similar to EMEE-MARS, and EMEE-GLM and EMEE-GLMNET led to comparable conclusions ( Table~\ref{Table: ST3},  Appendix E). The main differences lie in computational cost and flexibility. MARS and BART capture nonlinearities and interactions automatically, whereas GLM and GLMNET require the analyst to build these terms by hand, although GLMNET adds regularization and variable selection. MARS offered the best balance of speed and flexibility, while BART took substantially longer to run.

\subsection{Comparison Across Outcome Specifications}

 Tables~\ref{Table: ST1} and \ref{Table: ST2} (Appendix E) report EMEE M1 results for one ordinal outcome and eight binary outcomes with cut points $2,\ldots,9$. The ordinal outcome with cut points at 7 and 8 gave stronger evidence than the continuous or binary formulations. Most binary specifications had larger p-values, and even the best binary cut points (7 and 8) were weaker than the ordinal analysis.

\begin{figure}
\begin{center}
\begin{tabular}{c}
 \includegraphics[height=7cm, width=12cm]{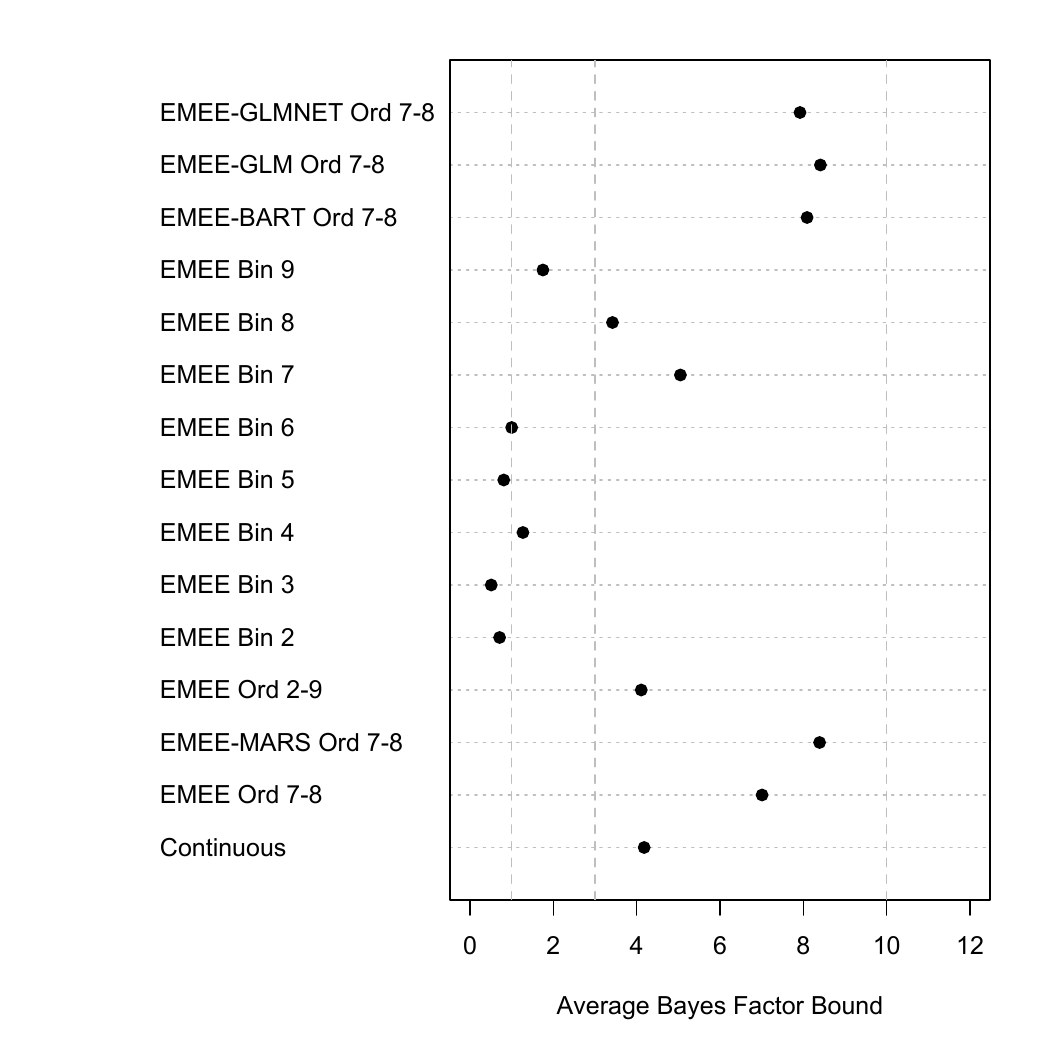}
\end{tabular}
\end{center}
\caption{Average of Bayes factor bound for different outcome types, where Ord 7-8 is the ordinal outcome with cut points at 7-8; Bin 7 is the binary outcome with cut point at 7. The Model M1 is considered for both the EMEE and EMEE-ML methods}
\label{ABF}
\end{figure}

To summarize evidence on a common scale, we computed Bayes factor bounds \cite{Kass_Raftery_1995} from p-values using the calibration of \cite{Sellke_etal_2001}, $BF \approx \frac{1}{-e p \ln(p)}$ for $p < 1/e$. We interpret values using the guidelines of \cite{Jeffreys_1961}: 1--3 anecdotal, 3--10 moderate, and above 10 strong evidence for the alternative. Figure~\ref{ABF} shows average bounds across specifications. The average rose from 4.18 (continuous WCLS) to 7.01 (ordinal EMEE), and all machine-learning nuisance estimators exceeded 7.9. Most binary bounds were near or below one. Together, these results indicate that dichotomization discards information, and that flexible nuisance estimation does not materially change the estimated effects.

\section{Simulation Study}\label{sim}

We evaluate the finite-sample performance of the proposed estimators in two settings. A data-driven simulation mimics the StayWell MRT analyzed in Section~\ref{appl}, and an exploratory simulation varies the outcome dimension and the nuisance dimension. All results are based on 500 independent Monte Carlo replications.

\subsection{Data-Driven Simulation}

We considered $N=50$ and $N=100$ participants, each observed over $T=60$ decision points, with full availability ($\tau_t=1$) and randomization probability $P(\boldsymbol A_t \mid \boldsymbol H_t)=1/7$ for each category, matching the original MRT scheme.

Under generating Model M1, the nuisance regression includes four covariates: two baseline variables, $\boldsymbol X_1\in\{0,1\}$ with $P(\boldsymbol X_1=1)=0.75$ and $\boldsymbol X_2\in\{0,1,2\}$ with probabilities $(0.3,0.5,0.2)$; a time effect $\boldsymbol X_{3t}=\min(t-1,\,13)$; and a time-varying covariate $\boldsymbol X_{4t}\in\{0,1,2\}$ with uniform probabilities. The moderators are $\boldsymbol X_1$ and $\boldsymbol X_{4t}$. The ordinal outcome satisfies $P(\boldsymbol Y_t\ge1)=0.50$ and $P(\boldsymbol Y_t\ge2)=0.25$, and the true parameters equal the EMEE M1 estimates in Table~\ref{Table: T1}.

Table~\ref{Table: T2} reports EMEE and EMEE-MARS under Model M1. Bias is negligible at both sample sizes, empirical standard deviations agree closely with average standard errors, and coverage is close to 95\%. Variability falls as $N$ increases, so the variance estimator and resulting intervals appear valid in a setting resembling StayWell.

\begin{table}[h]
\centering
\caption{
Multiple-Category intervention effect estimation. 
Data are generated by Model M1.
Intervention effects are estimated by Model M1. 
`m' is the intervention category $m$. 
$\boldsymbol\beta_m$is the true value of the $\boldsymbol\beta$ estimates. 
`Est' is the average estimate. 
`SD' is the Monte Carlo standard deviation of the estimate. 
`SE' is the average of the asymptotic standard deviation of the estimate. 
`CP' is the coverage probability. 
}
\label{Table: T2}
\scriptsize
\begin{tabular}{rllrrrrrrrrrrrrrrrr}
  \hline
 $m$ & $\boldsymbol\beta_m$ & Est & SE  & SD  & CP & Est & SE  & SD  & CP & Est & SE  & SD  & CP & Est & SE  & SD  & CP\\ 
  \multicolumn{2}{c}{}  & \multicolumn{8}{c}{$N$=$50$ and $T$=$60$} & \multicolumn{8}{c}{$N$=$100$ and $T$=$60$} \\
  \multicolumn{2}{c}{}  & \multicolumn{4}{c}{EMEE-MARS} & \multicolumn{4}{c}{EMEE}  & \multicolumn{4}{c}{EMEE-MARS} & \multicolumn{4}{c}{EMEE}  \\
  \hline
        1 & 0.252 & 0.247 & 0.219 & 0.219 & 0.956 & 0.244 & 0.204 & 0.211 & 0.928 & 0.263 & 0.150 & 0.152 & 0.956 & 0.263 & 0.144 & 0.150 & 0.936 \\ 
        ~ & -0.097 & -0.093 & 0.207 & 0.207 & 0.962 & -0.089 & 0.191 & 0.198 & 0.940 & -0.102 & 0.141 & 0.142 & 0.940 & -0.103 & 0.135 & 0.141 & 0.926 \\ 
        ~ & -0.166 & -0.162 & 0.189 & 0.187 & 0.958 & -0.164 & 0.183 & 0.183 & 0.946 & -0.172 & 0.132 & 0.130 & 0.954 & -0.172 & 0.130 & 0.130 & 0.950 \\ 
        ~ & -0.244 & -0.236 & 0.186 & 0.182 & 0.946 & -0.238 & 0.180 & 0.177 & 0.946 & -0.256 & 0.129 & 0.127 & 0.960 & -0.256 & 0.127 & 0.126 & 0.946 \\ 
        2 & 0.250 & 0.252 & 0.218 & 0.228 & 0.948 & 0.248 & 0.202 & 0.223 & 0.922 & 0.256 & 0.149 & 0.154 & 0.936 & 0.257 & 0.143 & 0.152 & 0.932 \\ 
        ~ & -0.224 & -0.224 & 0.202 & 0.210 & 0.948 & -0.219 & 0.185 & 0.204 & 0.916 & -0.229 & 0.137 & 0.138 & 0.954 & -0.230 & 0.132 & 0.137 & 0.940 \\ 
        ~ & -0.119 & -0.122 & 0.196 & 0.202 & 0.952 & -0.123 & 0.192 & 0.197 & 0.944 & -0.111 & 0.137 & 0.140 & 0.940 & -0.111 & 0.134 & 0.141 & 0.934 \\ 
        ~ & -0.034 & -0.037 & 0.186 & 0.191 & 0.946 & -0.036 & 0.180 & 0.187 & 0.936 & -0.037 & 0.130 & 0.135 & 0.936 & -0.037 & 0.128 & 0.133 & 0.930 \\ 
        3 & 0.210 & 0.202 & 0.222 & 0.229 & 0.944 & 0.199 & 0.206 & 0.222 & 0.926 & 0.214 & 0.151 & 0.148 & 0.962 & 0.216 & 0.146 & 0.146 & 0.950 \\ 
        ~ & -0.118 & -0.114 & 0.207 & 0.219 & 0.948 & -0.108 & 0.191 & 0.212 & 0.924 & -0.119 & 0.141 & 0.139 & 0.946 & -0.120 & 0.136 & 0.138 & 0.932 \\ 
        ~ & -0.126 & -0.125 & 0.193 & 0.191 & 0.958 & -0.127 & 0.186 & 0.187 & 0.954 & -0.125 & 0.134 & 0.135 & 0.934 & -0.124 & 0.132 & 0.134 & 0.938 \\ 
        ~ & -0.146 & -0.139 & 0.187 & 0.182 & 0.954 & -0.140 & 0.182 & 0.177 & 0.950 & -0.152 & 0.130 & 0.127 & 0.960 & -0.153 & 0.127 & 0.126 & 0.952 \\ 
        4 & 0.135 & 0.129 & 0.224 & 0.227 & 0.962 & 0.126 & 0.208 & 0.220 & 0.944 & 0.153 & 0.153 & 0.154 & 0.948 & 0.154 & 0.148 & 0.153 & 0.954 \\ 
        ~ & -0.041 & -0.038 & 0.208 & 0.220 & 0.958 & -0.034 & 0.192 & 0.212 & 0.916 & -0.051 & 0.142 & 0.141 & 0.950 & -0.052 & 0.137 & 0.141 & 0.932 \\ 
        ~ & -0.032 & -0.034 & 0.190 & 0.189 & 0.958 & -0.034 & 0.184 & 0.187 & 0.950 & -0.039 & 0.132 & 0.134 & 0.944 & -0.038 & 0.130 & 0.133 & 0.934 \\ 
        ~ & -0.135 & -0.126 & 0.187 & 0.184 & 0.962 & -0.126 & 0.180 & 0.180 & 0.954 & -0.146 & 0.130 & 0.129 & 0.950 & -0.146 & 0.127 & 0.128 & 0.944 \\ 
        5 & 0.299 & 0.300 & 0.217 & 0.218 & 0.950 & 0.297 & 0.201 & 0.212 & 0.926 & 0.309 & 0.148 & 0.151 & 0.956 & 0.309 & 0.143 & 0.149 & 0.952 \\ 
        ~ & -0.187 & -0.187 & 0.203 & 0.215 & 0.940 & -0.181 & 0.187 & 0.208 & 0.900 & -0.191 & 0.139 & 0.140 & 0.956 & -0.192 & 0.134 & 0.138 & 0.946 \\ 
        ~ & -0.206 & -0.216 & 0.193 & 0.187 & 0.940 & -0.216 & 0.187 & 0.182 & 0.944 & -0.213 & 0.135 & 0.138 & 0.956 & -0.212 & 0.133 & 0.137 & 0.946 \\ 
        ~ & -0.147 & -0.139 & 0.184 & 0.173 & 0.960 & -0.139 & 0.176 & 0.170 & 0.962 & -0.157 & 0.128 & 0.126 & 0.964 & -0.157 & 0.126 & 0.125 & 0.960 \\ 
        6 & 0.103 & 0.098 & 0.228 & 0.237 & 0.952 & 0.095 & 0.215 & 0.232 & 0.926 & 0.113 & 0.156 & 0.157 & 0.964 & 0.114 & 0.151 & 0.156 & 0.952 \\ 
        ~ & -0.014 & -0.018 & 0.213 & 0.226 & 0.942 & -0.013 & 0.200 & 0.221 & 0.910 & -0.020 & 0.145 & 0.150 & 0.956 & -0.021 & 0.141 & 0.149 & 0.946 \\ 
        ~ & -0.130 & -0.119 & 0.195 & 0.182 & 0.956 & -0.122 & 0.189 & 0.178 & 0.946 & -0.130 & 0.136 & 0.133 & 0.958 & -0.129 & 0.133 & 0.133 & 0.956 \\ 
        ~ & -0.134 & -0.122 & 0.188 & 0.182 & 0.958 & -0.122 & 0.182 & 0.178 & 0.960 & -0.139 & 0.131 & 0.134 & 0.946 & -0.139 & 0.129 & 0.132 & 0.948 \\   
        \hline
\end{tabular}
\end{table}

Under generating Model M2, the nuisance regression includes a larger set of baseline and time-varying covariates to create a more challenging high-dimensional setting. The baseline covariates are $\boldsymbol X_1\sim\text{Normal}(38,\,10.6^2)$ and binary $\boldsymbol X_2,\ldots,\boldsymbol X_7$ with $P(\boldsymbol X_2=1)=0.85$, $P(\boldsymbol X_3=1)=0.6$, $P(\boldsymbol X_4=1)=0.5$, $P(\boldsymbol X_5=1)=0.69$, $P(\boldsymbol X_6=1)=0.75$, and $P(\boldsymbol X_7=1)=0.95$, together with $\boldsymbol X_8\in\{0,1,2\}$ with probabilities $(0.3,0.5,0.2)$. The time factor is $\boldsymbol X_{9t}=\min(t-1,\,13)$, and the time-dependent factor $\boldsymbol X_{10t}\in\{0,1,2\}$ is uniform. The moderators are $\boldsymbol X_6$ and $\boldsymbol X_{10t}$. The ordinal outcome has the same marginal distribution as under Model M1, and the true parameters equal the EMEE M2 estimates in Table~\ref{Table: T1}.

Table~\ref{Table: T3} reports results under Model M2. Because the original EMEE estimator sometimes failed numerically, owing to the larger nuisance dimension and highly imbalanced baseline covariates, we evaluate only EMEE-MARS here. Bias remains negligible, standard errors are accurate, and coverage stays near the nominal level.

\begin{table}[h]
\centering
\caption{
Multiple-Category intervention effect estimation. 
Data are generated by Model M2.
Intervention effects are estimated by Models M1 and M2. 
`m' is the intervention category $m$. 
$\boldsymbol\beta_m$is the true value of the $\boldsymbol\beta$ estimates. 
`Est' is the average estimate. 
`SD' is for the Monte Carlo standard deviation of the estimate. 
`SE' is the average of the asymptotic standard deviation of the estimate. 
`CP' is the coverage probability. 
}
\label{Table: T3}
\scriptsize
\begin{tabular}{rllrrrrrrrrrrrrrrrr}
  \hline
 $m$ & $\boldsymbol\beta_m$ & Est & SE  & SD  & CP & Est & SE  & SD  & CP & Est & SE  & SD  & CP & Est & SE  & SD  & CP\\ 
  \multicolumn{2}{c}{}  & \multicolumn{8}{c}{$N$=$50$ and $T$=$60$} & \multicolumn{8}{c}{$N$=$100$ and $T$=$60$} \\
  \multicolumn{2}{c}{}  & \multicolumn{4}{c}{EMEE-MARS M1} & \multicolumn{4}{c}{EMEE-MARS M2}  & \multicolumn{4}{c}{EMEE-MARS M1} & \multicolumn{4}{c}{EMEE-MARS M2}  \\
  \hline
      1 & 0.240 & 0.259 & 0.218 & 0.206 & 0.960 & 0.258 & 0.217 & 0.205 & 0.964 & 0.242 & 0.150 & 0.158 & 0.930 & 0.242 & 0.150 & 0.158 & 0.934 \\ 
        ~ & -0.090 & -0.101 & 0.206 & 0.205 & 0.956 & -0.101 & 0.205 & 0.203 & 0.954 & -0.091 & 0.142 & 0.154 & 0.924 & -0.091 & 0.141 & 0.154 & 0.920 \\ 
        ~ & -0.162 & -0.173 & 0.188 & 0.192 & 0.946 & -0.173 & 0.187 & 0.193 & 0.940 & -0.164 & 0.131 & 0.133 & 0.948 & -0.164 & 0.130 & 0.132 & 0.946 \\ 
        ~ & -0.248 & -0.259 & 0.184 & 0.180 & 0.950 & -0.259 & 0.183 & 0.180 & 0.944 & -0.246 & 0.128 & 0.128 & 0.960 & -0.246 & 0.127 & 0.127 & 0.956 \\ 
        2 & 0.236 & 0.249 & 0.216 & 0.213 & 0.960 & 0.249 & 0.215 & 0.212 & 0.960 & 0.250 & 0.149 & 0.155 & 0.952 & 0.250 & 0.148 & 0.154 & 0.952 \\ 
        ~ & -0.219 & -0.230 & 0.201 & 0.205 & 0.944 & -0.231 & 0.199 & 0.203 & 0.950 & -0.228 & 0.138 & 0.140 & 0.952 & -0.227 & 0.137 & 0.140 & 0.948 \\ 
        ~ & -0.111 & -0.112 & 0.195 & 0.197 & 0.942 & -0.113 & 0.193 & 0.197 & 0.940 & -0.123 & 0.136 & 0.135 & 0.948 & -0.123 & 0.135 & 0.136 & 0.952 \\ 
        ~ & -0.029 & -0.028 & 0.184 & 0.180 & 0.954 & -0.028 & 0.183 & 0.180 & 0.958 & -0.032 & 0.128 & 0.134 & 0.944 & -0.032 & 0.127 & 0.133 & 0.950 \\ 
        3 & 0.204 & 0.210 & 0.220 & 0.217 & 0.960 & 0.211 & 0.219 & 0.215 & 0.958 & 0.209 & 0.151 & 0.156 & 0.936 & 0.209 & 0.150 & 0.156 & 0.932 \\ 
        ~ & -0.116 & -0.120 & 0.206 & 0.212 & 0.932 & -0.122 & 0.205 & 0.211 & 0.934 & -0.116 & 0.141 & 0.149 & 0.952 & -0.117 & 0.140 & 0.150 & 0.948 \\ 
        ~ & -0.124 & -0.133 & 0.191 & 0.186 & 0.972 & -0.133 & 0.190 & 0.185 & 0.970 & -0.123 & 0.133 & 0.124 & 0.956 & -0.122 & 0.132 & 0.124 & 0.958 \\ 
        ~ & -0.156 & -0.157 & 0.185 & 0.180 & 0.950 & -0.156 & 0.183 & 0.180 & 0.952 & -0.158 & 0.129 & 0.128 & 0.960 & -0.158 & 0.128 & 0.128 & 0.946 \\ 
        4 & 0.133 & 0.149 & 0.223 & 0.230 & 0.946 & 0.149 & 0.222 & 0.227 & 0.942 & 0.143 & 0.152 & 0.154 & 0.960 & 0.143 & 0.152 & 0.154 & 0.964 \\ 
        ~ & -0.039 & -0.048 & 0.208 & 0.213 & 0.930 & -0.049 & 0.207 & 0.210 & 0.936 & -0.049 & 0.142 & 0.149 & 0.936 & -0.049 & 0.141 & 0.149 & 0.938 \\ 
        ~ & -0.031 & -0.045 & 0.188 & 0.188 & 0.946 & -0.045 & 0.187 & 0.189 & 0.948 & -0.027 & 0.131 & 0.127 & 0.952 & -0.027 & 0.130 & 0.127 & 0.942 \\ 
        ~ & -0.143 & -0.151 & 0.185 & 0.189 & 0.944 & -0.150 & 0.184 & 0.188 & 0.940 & -0.140 & 0.129 & 0.125 & 0.950 & -0.140 & 0.128 & 0.125 & 0.942 \\ 
        5 & 0.294 & 0.308 & 0.215 & 0.209 & 0.952 & 0.307 & 0.214 & 0.209 & 0.954 & 0.303 & 0.148 & 0.156 & 0.932 & 0.303 & 0.147 & 0.156 & 0.934 \\ 
        ~ & -0.195 & -0.208 & 0.202 & 0.202 & 0.960 & -0.207 & 0.201 & 0.201 & 0.960 & -0.202 & 0.138 & 0.145 & 0.944 & -0.202 & 0.137 & 0.145 & 0.948 \\ 
        ~ & -0.196 & -0.212 & 0.193 & 0.194 & 0.942 & -0.210 & 0.191 & 0.193 & 0.942 & -0.199 & 0.134 & 0.130 & 0.964 & -0.198 & 0.133 & 0.129 & 0.962 \\ 
        ~ & -0.143 & -0.148 & 0.182 & 0.182 & 0.962 & -0.148 & 0.181 & 0.181 & 0.968 & -0.141 & 0.127 & 0.129 & 0.952 & -0.141 & 0.126 & 0.130 & 0.946 \\ 
        6 & 0.096 & 0.107 & 0.226 & 0.222 & 0.948 & 0.107 & 0.225 & 0.221 & 0.948 & 0.109 & 0.156 & 0.160 & 0.936 & 0.109 & 0.155 & 0.160 & 0.932 \\ 
        ~ & -0.018 & -0.030 & 0.212 & 0.215 & 0.948 & -0.030 & 0.211 & 0.213 & 0.954 & -0.029 & 0.146 & 0.145 & 0.954 & -0.030 & 0.145 & 0.144 & 0.952 \\ 
        ~ & -0.126 & -0.129 & 0.194 & 0.188 & 0.962 & -0.128 & 0.193 & 0.187 & 0.956 & -0.137 & 0.135 & 0.144 & 0.928 & -0.137 & 0.134 & 0.143 & 0.924 \\ 
        ~ & -0.130 & -0.125 & 0.186 & 0.181 & 0.960 & -0.126 & 0.185 & 0.180 & 0.956 & -0.131 & 0.130 & 0.136 & 0.928 & -0.131 & 0.129 & 0.136 & 0.930 \\
        \hline
\end{tabular}
\end{table}




Estimates were similar under working Models M1 and M2 despite their different nuisance specifications, which is consistent with the robustness property in Section~\ref{additional}. Histograms and Q--Q plots of $\hat{\beta}_1$ from EMEE-MARS under Model M2 ($N=50$, $T=60$) in  Figure~\ref{hist_qq_beta} are approximately symmetric and close to the normal reference line, supporting the asymptotic normality in Theorem~\ref{theo1}. Overall, the data-driven results show negligible bias, reliable standard errors, and valid coverage, with EMEE-MARS remaining stable where EMEE may fail numerically.

\subsection{Exploratory Simulation}

This simulation examines whether more ordinal levels improve efficiency and whether EMEE-ML handles high-dimensional nuisance regressions, including cases where the nuisance dimension exceeds the sample size. We generate data for $N=50$ participants over $T=60$ decision points, with complete availability and uniform assignment across three categories, $P(\boldsymbol A_t \mid \boldsymbol H_t)=1/3$. The nuisance history is $\boldsymbol H_t=(\boldsymbol X_1,\ldots,\boldsymbol X_q)$ with $\boldsymbol X_j\sim N(0,1)$ independently, and the moderator is $\boldsymbol X_1$. We vary the nuisance dimension $q\in\{2,51,101\}$. The outcome has $K=2$, $4$, or $6$ levels, with cumulative probabilities $P(\boldsymbol Y_t\ge k)$ equal to $\tfrac{1}{2}, \tfrac{1}{4}$ for $K=2$; $\tfrac{4}{5}, \tfrac{3}{5}, \tfrac{2}{5}, \tfrac{1}{5}$ for $K=4$; and $\tfrac{6}{7}, \tfrac{5}{7}, \tfrac{4}{7}, \tfrac{3}{7}, \tfrac{2}{7}, \tfrac{1}{7}$ for $K=6$.

Table~\ref{Table: T4} reports EMEE-MARS results. Bias is negligible across all $q$ and $K$, standard deviations agree with standard errors, and coverage stays near 95\%. Variability generally falls as $K$ increases, with $K=4$ typically more efficient than $K=2$. EMEE-MARS also remains stable when $q$ exceeds $N$, indicating that the framework handles high-dimensional nuisance models.

\begin{table}[h]
\centering
\caption{
Multiple-Category intervention effect estimation at $N$=$50$ and $T$=$60$ under the EMEE-MARS method. `m' is the intervention category $m$. 
$\boldsymbol\beta_m$is the true value of the $\boldsymbol\beta$ estimates. `Est' is the average estimate. `SD' is the Monte Carlo standard deviation of the estimate. `SE' is the average of the asymptotic standard deviation of the estimate. `CP' is the coverage probability. 
}
\label{Table: T4}
\scriptsize
\begin{tabular}{rllrrrrrrrrrrrr}
  \hline
 $m$ & $\boldsymbol\beta_m$ & Est & SE  & SD  & CP & Est & SE  & SD  & CP & Est & SE  & SD  & CP\\ 
 \hline
  \multicolumn{2}{c}{}  & \multicolumn{4}{c}{$K=2$ and $q=2$} & \multicolumn{4}{c}{$K=4$ and $q=2$} & \multicolumn{4}{c}{$K=6$ and $q=2$}\\
    1 & 0.100 & 0.099 & 0.048 & 0.046 & 0.974 & 0.098 & 0.030 & 0.030 & 0.938 & 0.097 & 0.028 & 0.027 & 0.968 \\ 
        ~ & 0.050 & 0.052 & 0.049 & 0.049 & 0.960 & 0.049 & 0.030 & 0.031 & 0.954 & 0.044 & 0.028 & 0.030 & 0.936 \\ 
        2 & -0.100 & -0.097 & 0.052 & 0.051 & 0.944 & -0.101 & 0.034 & 0.038 & 0.922 & -0.101 & 0.033 & 0.033 & 0.950 \\ 
        ~ & 0.050 & 0.050 & 0.053 & 0.056 & 0.950 & 0.048 & 0.035 & 0.037 & 0.930 & 0.048 & 0.033 & 0.034 & 0.952 \\
  \multicolumn{2}{c}{}  & \multicolumn{4}{c}{$K=2$ and $q=51$} & \multicolumn{4}{c}{$K=4$ and $q=51$} & \multicolumn{4}{c}{ $K=6$ and $q=51$}\\ 
 1 & 0.100 & 0.098 & 0.048 & 0.050 & 0.942 & 0.097 & 0.029 & 0.029 & 0.942 & 0.095 & 0.028 & 0.026 & 0.960 \\
        ~ & 0.050 & 0.051 & 0.048 & 0.048 & 0.944 & 0.050 & 0.030 & 0.031 & 0.948 & 0.046 & 0.028 & 0.028 & 0.954 \\ 
        2 & -0.100 & -0.097 & 0.052 & 0.053 & 0.938 & -0.102 & 0.034 & 0.034 & 0.946 & -0.100 & 0.032 & 0.031 & 0.960 \\ 
        ~ & 0.050 & 0.052 & 0.053 & 0.053 & 0.948 & 0.053 & 0.035 & 0.034 & 0.958 & 0.051 & 0.033 & 0.034 & 0.948 \\
\multicolumn{2}{c}{}  & \multicolumn{4}{c}{ $K=2$ and $q=101$} & \multicolumn{4}{c}{ $K=4$ and $q=101$} & \multicolumn{4}{c}{ $K=6$ and $q=101$}\\
   1 & 0.100 & 0.099 & 0.047 & 0.047 & 0.960 & 0.095 & 0.029 & 0.029 & 0.944 & 0.092 & 0.028 & 0.027 & 0.950 \\ 
        ~ & 0.050 & 0.046 & 0.048 & 0.050 & 0.944 & 0.047 & 0.030 & 0.031 & 0.954 & 0.041 & 0.028 & 0.028 & 0.940 \\ 
        2 & -0.100 & -0.099 & 0.052 & 0.052 & 0.956 & -0.099 & 0.034 & 0.033 & 0.962 & -0.101 & 0.032 & 0.033 & 0.942 \\ 
        ~ & 0.050 & 0.047 & 0.052 & 0.054 & 0.960 & 0.052 & 0.034 & 0.036 & 0.954 & 0.046 & 0.032 & 0.033 & 0.940 \\
   \hline
\end{tabular}
\end{table}

\section{Discussion}\label{disc}
We proposed a machine-learning-assisted estimating equation framework for marginal causal excursion effects in micro-randomized trials with multi-category interventions and ordinal proximal outcomes. EMEE-ML extends EMEE by using flexible machine-learning methods for nuisance estimation while keeping the semiparametric estimating equation structure. This matters in mobile health studies, which often involve complex longitudinal data, multiple intervention options, and many potential covariates.

Theoretically, the estimating equation is unbiased at the true excursion-effect parameter for any specification of the nuisance regression, and it satisfies Neyman orthogonality, so nuisance-estimation errors do not contribute first-order bias when the excursion-effect model is correctly specified. Under standard regularity conditions, the estimator is consistent and asymptotically normal, which supports valid confidence intervals and tests. In simulations, the estimator showed negligible bias, accurate standard errors, and coverage close to the nominal level. EMEE-MARS remained stable where EMEE sometimes encountered numerical singularity or convergence problems. The exploratory simulations also suggest that retaining more ordinal levels may improve efficiency. In the StayWell application, the ordinal formulation gave stronger evidence for intervention effects than continuous or binary analyses, and the estimates were largely stable across nuisance models and machine-learning implementations. In our experience, careful tuning matters for stable nuisance estimates, and cross-validation is a principled way to balance bias and variance.

\subsection*{Limitations and Future Directions}
The current framework assumes fully observed proximal outcomes, yet MRTs often lose outcomes to non-response, device failure, or app disengagement, so a doubly robust extension for missing data would broaden its use. The asymptotic theory also holds the number of decision points $T$ fixed while $N$ grows. Future work could allow both $N$ and $T$ to grow, which would support long-duration interventions. The framework further assumes a fixed set of intervention categories, and extending it to adaptive, continuous, or individualized doses would widen its scope. Sample size and power methods for ordinal outcomes with multiple intervention categories are also needed for study planning. Finally, although we used cumulative log-link models, the estimating equation framework can accommodate probit and complementary log-log links, and a systematic comparison of these would clarify their relative strengths.

\subsection*{Concluding Remarks}
EMEE-ML offers a robust, theoretically grounded, and computationally practical approach to estimating causal excursion effects in MRTs with ordinal outcomes and multi-category interventions. By combining semiparametric estimating equations with machine learning, it handles high-dimensional nuisance parameters and model uncertainty while preserving valid inference, and we hope it adds a useful tool to the causal inference toolkit for MRTs.


\backmatter


\section*{Data Availability Statement}
The StayWell Phase-3 dataset used to demonstrate the proposed causal effect estimator in Section 3 is available from the co-author, Dr Adrian Aguilera, aguila@berkeley.edu, upon reasonable request.

\section*{Declaration of Conflicting Interest}
The author(s) declared no potential conflicts of interest with respect to the research, authorship and/or publication of this article.

\section*{Acknowledgements}
The authors would like to thank the reviewers and editors for the valuable comments. 

\section*{Funding}
The author(s) disclosed receipt of the following financial support for the research, authorship, and/or publication of this article: This work has been partially supported by an Academic Research Fund (AcRF) Tier 2, Ministry of Education (MOE), Singapore (MOE-T2EP20122-0013) to Dr Bibhas Chakraborty (Duke-NUS, Singapore); start-up grant from United Arab Emirates University, UAE (Grant Code: G00005696) to Dr Jing Xu. The StayWell study has been funded by the Health Resources \& Services Administration (HRSA) Coronavirus Aid, Relief, and Economic Security (CARES) grant (T1NHP39159) to Dr Adrian Aguilera (University of California, Berkeley, USA).


%
  \bibliographystyle{biom} 
\bibliography{wileyNJD-AMA}







\appendix

\section*{Appendix A.  StayWell Phase-III Study Random Arm: MRT Design and Baseline Characteristics}
\begin{figure}[htbp]
\begin{center}
\begin{tabular}{c}
 \includegraphics[height=7cm, width=12cm]{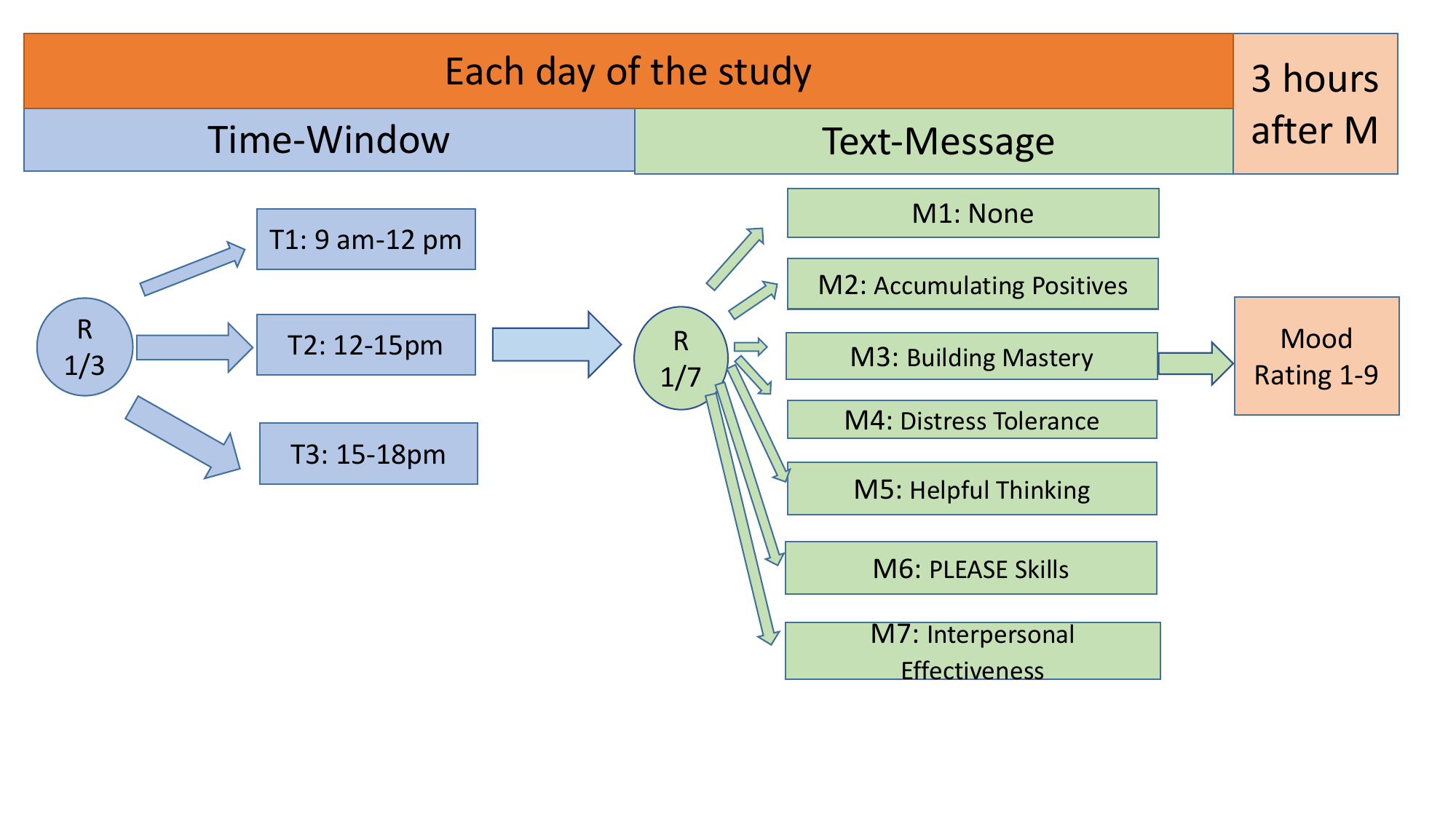}
\end{tabular}
\end{center}
\caption{Micro-randomized trial design of the StayWell study, illustrating daily randomization to one of three time windows followed by randomization to one of seven text-message categories, with mood assessed three hours after message delivery. R=Randomization, M=Message, T=Time, Study Period=60 days}
\label{MRT_StayWellPh3}
\end{figure}

This section provides an MRT design plot ( Figure \ref{MRT_StayWellPh3}) and a baseline characteristics table ( Table \ref{baseline}) for the random arm of StayWell Phase--III Study.

\begin{table}[htbp] 
\centering 
\caption{Baseline characteristics of participants in the Random Arm of the StayWell Phase III study ($N=373$).} \label{tab:baseline} 
\begin{tabular}{lc} 
\hline 
Characteristic & Value \\ 
\hline 
Age, mean (SD) & 38.07 (10.60) \\ 
Female, $n$ (\%) & 310 (83.11) \\ 
English-speaking, $n$ (\%) & 357 (95.71) \\ 
High education level, $n$ (\%) & 213 (57.10) \\ 
Employed full-time, $n$ (\%) & 185 (49.60) \\ 
White ethnicity, $n$ (\%) & 253 (67.83) \\ 
PHQ score, mean (SD) & 10.86 (5.71) \\ 
GAD score, mean (SD) & 9.85 (5.44) \\ 
High stress frequency, $n$ (\%) & 245 (65.68) \\ 
Good or better health status, $n$ (\%) & 280 (75.07) \\ 
Struggling with basic needs, $n$ (\%) & 275 (73.73) \\ 
\hline 
\end{tabular}\label{baseline}
\end{table}

\section*{Appendix B.  Theoretical Proof}

\subsection*{ Proof of Theorem \ref{theo1}}\label{proof_theo1}
\begin{lemma}\label{lem2}
For every $m^{\prime}=1, \ldots, M$,
$$
E\left[W_t\left(A_{m^{\prime} t}-\tilde{p}_{m^{\prime} t}\right) \mid \boldsymbol H_t, I_t=1\right]=0.
$$
\end{lemma}
\begin{proof}
\begin{equation*}
\text{Let} \quad 
p_{0 t}=1-\sum_{m=1}^M p_{m t}, \quad \tilde{p}_{0 t}=1-\sum_{m=1}^M \tilde{p}_{m t}.
\end{equation*}
By the definition of $W_t$, when $A_{m^{\prime} t}=1$,
$$
W_t=\frac{\tilde{p}_{m^{\prime} t}}{p_{m^{\prime} t}},
$$
while under the control condition $A_t=0$,
$$
W_t=\frac{\tilde{p}_{0 t}}{p_{0 t}}.
$$
More generally, $W_t$ is the likelihood ratio that changes the distribution of treatment conditional on $\boldsymbol H_t$ from probabilities
$\left(p_{0 t}, p_{1 t}, \ldots, p_{M t}\right)$ to
$\left(\tilde{p}_{0 t}, \tilde{p}_{1 t}, \ldots, \tilde{p}_{M t}\right).$ It follows that
$$
E\left(W_t \mid \boldsymbol H_t, I_t=1\right)=p_{0 t} \frac{\tilde{p}_{0 t}}{p_{0 t}}+\sum_{m=1}^M p_{m t} \frac{\tilde{p}_{m t}}{p_{m t}}=1
$$
and
$$
E\left(W_t A_{m^{\prime} t} \mid \boldsymbol H_t, I_t=1\right)=p_{m^{\prime} t} \frac{\tilde{p}_{m^{\prime} t}}{p_{m^{\prime} t}}=\tilde{p}_{m^{\prime} t}.
$$
Consequently,
$$
\begin{aligned}
E\left[W_t\left(A_{m^{\prime} t}-\tilde{p}_{m^{\prime} t}\right) \mid \boldsymbol H_t, I_t=1\right] =&E\left(W_t A_{m^{\prime} t} \mid \boldsymbol H_t, I_t=1\right)-\tilde{p}_{m^{\prime} t} E\left(W_t \mid \boldsymbol H_t, I_t=1\right)\\
=&\tilde{p}_{m^{\prime} t}-\tilde{p}_{m^{\prime} t}\\
=&0. \quad \square
\end{aligned}
$$
\end{proof}

\noindent Let $\boldsymbol\mu^{(1)}$ and $\boldsymbol\mu^{(2)}$ be two arbitrary admissible nuisance functions, and let $h_{k t}^{(1)}$ and $h_{k t}^{(2)}$ denote the corresponding quantities defined in Section \ref{re}. The parts of $U_{k t}$ and the treatment-centering vector do not depend on $\boldsymbol\mu$. Therefore,
\begin{align*}
& \mathcal{\boldsymbol U}_i\left(\boldsymbol\mu^{(1)}, \boldsymbol\beta_0\right)-\mathcal{\boldsymbol U}_i\left(\boldsymbol\mu^{(2)}, \boldsymbol\beta_0\right) =-\sum_{t=1}^T \sum_{k=1}^K I_{i t} W_{i t}\left\{h_{i k t}^{(1)}-h_{i k t}^{(2)}\right\}\left[\begin{array}{c}
\left(A_{i 1 t}-\tilde{p}_{i 1 t}\right) f_{i 1 t} \\
\vdots \\
\left(A_{i M t}-\tilde{p}_{i M t}\right) f_{i M t}
\end{array}\right].
\end{align*}
For fixed $i, t, k$, the difference
$h_{i k t}^{(1)}-h_{i k t}^{(2)}$ is measurable with respect to $\boldsymbol H_{i t}$ once $\boldsymbol\beta_0$ is fixed. Applying Lemma \ref{lem2} component-wise gives
$$
E\left[I_{i t} W_{i t}\left\{h_{i k t}^{(1)}-h_{i k t}^{(2)}\right\}\left(A_{i m^{\prime} t}-\tilde{p}_{i m^{\prime} t}\right) f_{i m^{\prime} t}\right]=0
$$
for every $m^{\prime}=1, \ldots, M$. Hence,
$$
E\left\{\mathcal{\boldsymbol U}_i\left(\boldsymbol\mu^{(1)}, \boldsymbol\beta_0\right)\right\}=E\left\{\mathcal{\boldsymbol U}_i\left(\boldsymbol\mu^{(2)}, \boldsymbol\beta_0\right)\right\}.
$$
Lemma \ref{lem1} establishes that this common expectation equals zero under Equation (\ref{cee}). Therefore,
$$
E\left\{\mathcal{\boldsymbol U}_i\left(\boldsymbol\mu, \boldsymbol\beta_0\right)\right\}=0 \; \text{for every admissible} \; \boldsymbol\mu.
$$

Let $\boldsymbol\mu_{\varepsilon}=\boldsymbol\mu+\varepsilon \delta.$ The nuisance function enters the estimating equation only through $h_{k t}$. Since $h_{k t}$ is linear in the components of $\boldsymbol\mu$,
$$
\left.\frac{\partial}{\partial \varepsilon} h_{k t}\left(\boldsymbol\mu_{\varepsilon}, \boldsymbol\beta_0\right)\right|_{\varepsilon=0}
$$
is measurable with respect to $\boldsymbol H_t$. Differentiating under the expectation,
$$
\begin{aligned}
& \left.\frac{\partial}{\partial \varepsilon} E\left\{\mathcal{U}_i\left(\boldsymbol\mu_{\varepsilon}, \boldsymbol\beta_0\right)\right\}\right|_{\varepsilon=0} =-E\left[\left.\sum_{t=1}^T \sum_{k=1}^K I_{i t} W_{i t} \frac{\partial h_{i k t}\left(\boldsymbol\mu_{\varepsilon}, \boldsymbol\beta_0\right)}{\partial \varepsilon}\right|_{\varepsilon=0}\left[\begin{array}{c}
\left(A_{i 1 t}-\tilde{p}_{i 1 t}\right) f_{i 1 t} \\
\vdots \\
\left(A_{i M t}-\tilde{p}_{i M t}\right) f_{i M t}
\end{array}\right]\right].
\end{aligned}
$$
Every component of the expectation is zero by Lemma \ref{lem2} and iterated expectation. 
Hence the Gateaux derivative is zero. 
Alternatively, 
$\boldsymbol\mu \mapsto E\left\{\mathcal{U}_i\left(\boldsymbol\mu, \beta_0\right)\right\}$
is identically zero and therefore has zero derivative in every admissible direction.

\begin{lemma}\label{lem1}
Suppose (\ref{cee}) and Assumptions \ref{consistency} to \ref{ignorability} hold. Suppose $\boldsymbol\beta^{\star}$ is the true value of $\boldsymbol\beta$ corresponding to the data generating. 
Given an arbitrary nuisance parameter $\boldsymbol\mu$ or $\boldsymbol h$, we have
\begin{equation}
E\left\lbrace\sum_{k=1}^{K} \sum_{t=1}^{T} I_{t} W_{t} \left[ U_{kt} - h_{kt} \right] ( A_{m^{\prime}t} - \tilde{p}_{m^{\prime}t} )\boldsymbol f_{m^{\prime}t}\right\rbrace=0
\end{equation}
\end{lemma}

\begin{proof}
\begin{align*}
&E\left\lbrace\sum_{k=1}^{K} \sum_{t=1}^{T} I_{t} W_{t} \left[ U_{kt} - h_{kt} \right] ( A_{m^{\prime}t} - \tilde{p}_{m^{\prime}t} )\boldsymbol f_{m^{\prime}t}\right\rbrace
\\
=& E\left\lbrace \sum_{k=1}^{K} \sum_{t=1}^{T} \tau_{t} \boldsymbol f_{m^{\prime}t} E\left( W_{t} \left[ Y_{kt}\text{e}^{ -\sum_{m=1}^{M}A_{mt}\boldsymbol f_{mt}^{\top}\boldsymbol\beta_m^{\star} } - h_{kt} \right]( A_{m^{\prime}t} - \tilde{p}_{m^{\prime}t} ) \mid \boldsymbol H_t, I_t=1 \right) \right\rbrace 
\\
=& E\left\lbrace \sum_{k=1}^{K} \sum_{t=1}^{T} \tau_{t} \boldsymbol f_{m^{\prime}t} E\left( \left[ Y_{kt}\text{e}^{ -\boldsymbol f_{1t}^{\top}\boldsymbol\beta_1^{\star} } - h_{kt} \right] \mid A_{1t}=1, \boldsymbol H_t, I_t=1 \right)( 0- \tilde{p}_{m^{\prime}t} ) \tilde{p}_{1t} \right\rbrace 
\\
&+ \ldots +
\\
& E\left\lbrace \sum_{k=1}^{K} \sum_{t=1}^{T} \tau_{t} \boldsymbol f_{m^{\prime}t} E\left( \left[ Y_{kt}\text{e}^{ -\boldsymbol f_{m^{\prime}t}^{\top}\boldsymbol\beta_{m^{\prime}}^{\star} } - h_{kt} \right] \mid A_{m^{\prime}t}=1, \boldsymbol H_t, I_t=1 \right)( 1- \tilde{p}_{m^{\prime}t} ) \tilde{p}_{m^{\prime}t} \right\rbrace 
\\
&+ \ldots +
\\
& E\left\lbrace \sum_{k=1}^{K} \sum_{t=1}^{T} \tau_{t} \boldsymbol f_{m^{\prime}t} E\left( \left[ Y_{kt}\text{e}^{ -\boldsymbol f_{Mt}^{\top}\boldsymbol\beta_{M}^{\star} } - h_{kt} \right] \mid A_{Mt}=1, \boldsymbol H_t, I_t=1 \right)( 0- \tilde{p}_{m^{\prime}t} ) \tilde{p}_{Mt} \right\rbrace +
\\
& E\left\lbrace \sum_{k=1}^{K} \sum_{t=1}^{T} \tau_{t} \boldsymbol f_{m^{\prime}t} E\left( \left[ Y_{kt} - h_{kt}^{\star} \right] \mid \boldsymbol A_{t}=0, \boldsymbol H_t, I_t=1 \right)( 0- \tilde{p}_{m^{\prime}t} ) \left( 1- \sum_{m=1}^{M}\tilde{p}_{mt} \right) \right\rbrace 
\\
=& E\left\lbrace \sum_{k=1}^{K} \sum_{t=1}^{T} \tau_{t} \boldsymbol f_{m^{\prime}t}  E\left( \text{e}^{ -\boldsymbol f_{1t}^{\top}\boldsymbol\beta_M^{\star} } Y_{kt} \mid A_{1t}=1, \boldsymbol H_t, I_t=1 \right)( 0- \tilde{p}_{m^{\prime}t} ) \tilde{p}_{1t} \right\rbrace 
\\
-&E\left\lbrace \sum_{k=1}^{K} \sum_{t=1}^{T} \tau_{t} \boldsymbol f_{m^{\prime}t} E\left( Y_{kt} \mid \boldsymbol A_{t}=0, \boldsymbol H_t, I_t=1 \right) ( 0- \tilde{p}_{m^{\prime}t} ) \tilde{p}_{1t} \right\rbrace 
\\
&+ \ldots +
\\
& E\left\lbrace \sum_{k=1}^{K} \sum_{t=1}^{T} \tau_{t} \boldsymbol f_{m^{\prime}t}  E\left( \text{e}^{ -\boldsymbol f_{m^{\prime}t}^{\top}\boldsymbol\beta_{m^{\prime}}^{\star} } Y_{kt} \mid A_{m^{\prime}t}=1, \boldsymbol H_t, I_t=1 \right) ( 1- \tilde{p}_{m^{\prime}t} ) \tilde{p}_{m^{\prime}t} \right\rbrace \\
&-E\left\lbrace \sum_{k=1}^{K} \sum_{t=1}^{T} \tau_{t} \boldsymbol f_{m^{\prime}t}  E\left( Y_{kt} \mid \boldsymbol A_{t}=0, \boldsymbol H_t, I_t=1 \right) ( 1- \tilde{p}_{m^{\prime}t} ) \tilde{p}_{m^{\prime}t} \right\rbrace 
\\
&+ \ldots +
\\
& E\left\lbrace \sum_{k=1}^{K} \sum_{t=1}^{T} \tau_{t} \boldsymbol f_{m^{\prime}t}  E\left( \text{e}^{ -\boldsymbol f_{Mt}^{\top}\boldsymbol\beta_M^{\star} } Y_{kt} \mid A_{Mt}=1, \boldsymbol H_t, I_t=1 \right)( 0- \tilde{p}_{m^{\prime}t} ) \tilde{p}_{Mt} \right\rbrace 
\\
-&E\left\lbrace \sum_{k=1}^{K} \sum_{t=1}^{T} \tau_{t} \boldsymbol f_{m^{\prime}t} E\left( Y_{kt} \mid \boldsymbol A_{t}=0, \boldsymbol H_t, I_t=1 \right) ( 0- \tilde{p}_{m^{\prime}t} ) \tilde{p}_{Mt} \right\rbrace 
\\
=& 0. \quad \square
\end{align*}
\end{proof}
\noindent We now invoke Theorems 5.1 and 5.2 of Cheng \textit{et al}. \cite{Cheng_etal_2024} immediately obtain the consistent and asymptotic normal properties.

\subsection*{ Proof of Corollary \ref{cor1}}\label{proof_cor1}
By the assumed uniform law of large numbers,
\begin{equation*}
\sup _{\boldsymbol\beta \in \Theta}\left\|\mathbb{P}_N \mathcal{U}_i(\widehat{\boldsymbol\mu}, \beta)-E\left\{\mathcal{U}_i\left(\boldsymbol\mu^{\dagger}, \boldsymbol\beta\right)\right\}\right\|=o_p(1). 
\end{equation*}
By Theorem \ref{theo1},
\begin{equation*}
E\left\{\mathcal{U}_i\left(\boldsymbol\mu^{\dagger}, \boldsymbol\beta_0\right)\right\}=0.
\end{equation*}
Assumption 4 ensures that $\beta_0$ is the unique root of the population estimating equation for every admissible nuisance function, including $\mu^{\dagger}$. Standard consistency results for $Z$-estimators \cite{van2000asymptotic} therefore imply
$$
\widehat{\boldsymbol\beta} \xrightarrow{p} \boldsymbol\beta_0. \quad \square
$$

\section*{Appendix C. EMEE-BART Method}\label{bart}
We are interested in estimating the conditional expectation \( E(Y_{kt} \mid \boldsymbol H_t, A_{mt} = 1) \), that is, the expected proximal outcome of level \( k \), under intervention \( m \), at time \( t \), given the covariate history \( \boldsymbol H_t \). To flexibly model this relationship without imposing strong parametric assumptions, we employ Bayesian Additive Regression Trees (BART) \citep{Chipman_etal_2010}.

BART is particularly well-suited for estimating the nuisance component in our setting for several reasons. First, the covariate history \( \boldsymbol H_t \) may include many variables with complex interactions and nonlinear effects, which are difficult to specify parametrically. BART avoids the need for such specification by adaptively learning the relevant structure from the data. Second, BART provides full posterior distributions, allowing us to quantify uncertainty in the nuisance estimates. Third, because the proposed estimator is robust to misspecification of the nuisance model, we do not require exact convergence of the BART posterior; rather, any consistent estimator suffices, making BART a flexible and practical choice.

BART models the conditional mean as a sum of \( D \) regression trees:
\[
E(Y_{kt} \mid \boldsymbol H_t, A_{mt} = 1) = L\left( \sum_{d=1}^{D} g_{dkm}(\boldsymbol H_t) \right),
\]
where \( L(\cdot) \) denotes the link function (e.g., probit, logit, or expit) appropriate for binary outcomes, and each \( g_{dkm}(\cdot) \)—not to be confused with \( g_k(\cdot) \) defined in Section \ref{emee}—is a binary tree function with terminal node parameters. The model is completed with regularising priors on both tree structures and terminal node parameters, which effectively prevent overfitting while allowing complex nonlinear interactions and discontinuities to be captured.

For ordinal outcomes, we fit a separate BART model for each level \( k = 1, \ldots, K \), estimating \( E(Y_{kt} \mid \boldsymbol H_t, A_{mt} = 1) \) for each cumulative probability. This approach is analogous to fitting a series of binary regression models for the cumulative indicators \( Y_{kt} = I(Y_t \ge k) \), which is consistent with the cumulative link framework used in Section \ref{cee}.

We fit the BART model using the subset of observations where \( A_{mt} = 1 \). More generally, the model can be fitted using all time points with \( A_{mt} \) included as a predictor; for prediction, we fix \( A_{mt} = 1 \). Covariates in \( \boldsymbol H_t \) may include past outcomes, time trends, and participant-specific characteristics. For each MCMC iteration, we obtain a draw of the conditional mean \( \hat{\mu}_{mkt}^{(s)} = E^{(s)}(Y_{kt} \mid \boldsymbol H_t, A_{mt} = 1) \), where \( s = 1, \ldots, S \) indexes the posterior samples. These draws are then used to construct the estimating equation, with the final nuisance estimate \( \hat{\mu}_{mkt} \) taken as the posterior mean. The posterior standard deviation provides a natural measure of uncertainty, which can be used for sensitivity analyses or to assess the stability of the nuisance estimates.

We implement the BART model using the \texttt{bartMachine} \citep{Kapelner_Bleich_2016} or \texttt{BART} \citep{Manuguerra_etal_2020} package in R, with default priors and hyperparameters unless sensitivity analyses suggest otherwise. The number of trees is set to \( D = 200 \), and we run 1000 MCMC iterations after a 500-iteration burn-in. Convergence is assessed via trace plots of the log-likelihood and tree sizes. In practice, we recommend standardising continuous covariates to improve MCMC mixing, and setting the prior hyperparameters following the default recommendations of Chipman \textit{et al.} \citep{Chipman_etal_2010}. For large datasets, the \texttt{bartMachine} package offers parallelised computation, which can substantially reduce runtime.

Compared to parametric approaches such as logistic regression, BART offers several advantages: it automatically handles nonlinearities and interactions among covariates, requires no manual specification of basis functions, and provides full posterior intervals for the target conditional expectation, thereby directly quantifying uncertainty.

The primary limitation of BART is its computational cost, particularly in simulation studies. However, because the proposed estimator is robust—that is, the causal effect estimates are not affected by the accuracy of the nuisance parameter estimates—the BART method can be replaced by parametric or non-parametric methods, or by other machine learning approaches. This robustness justifies the use of BART even when computational resources are limited, as simpler approximations may suffice without compromising the validity of the causal effect estimates. The EMEE-MARS method is discussed separately in Appendix \ref{mars}.

\section*{Appendix D. EMEE-MARS Method}\label{mars}  
As an alternative to BART for estimating the nuisance component, we consider Multivariate Adaptive Regression Splines (MARS) \citep{Friedman_1991}. MARS is a nonparametric regression technique that flexibly models relationships between a response variable and a set of predictors without imposing strong parametric assumptions. It is particularly suited for high-dimensional settings where complex interactions and nonlinearities may exist.

MARS models the conditional expectation as an expansion in product spline basis functions:
\[
E(Y_{kt} \mid \boldsymbol H_t, A_{mt} = 1) = \sum_{d=0}^{D_{km}} a_{kmd} B_{kmd}(\boldsymbol H_t),
\]
where \( B_{km0}(\boldsymbol H_t) \equiv 1 \) is the intercept term, and each \( B_{kmd}(\boldsymbol H_t) \) for \( d \geq 1 \) is a basis function of the form
\[
B_{kmd}(\boldsymbol H_t) = \prod_{r=1}^{R_{kmd}} \left[ s_{kmrd} \left( H_{v_{kmrd}, t} - t_{kmrd} \right) \right]_+,
\]
with \( [\cdot]_+ = \max(0, \cdot) \), \( s_{kmrd} \in \{-1, 1\} \), and \( t_{kmrd} \) a knot location selected from the observed data. Each basis function involves a product of up to \( R_{kmd} \) variables, capturing interactions of order \( R_{kmd} \). The coefficient \( a_{kmd} \) is estimated via least squares, and the model is built through a forward/backward stepwise procedure that minimises a generalised cross-validation (GCV) criterion to prevent overfitting \citep{Friedman_1991}. This adaptive procedure automatically selects relevant predictors, knot locations, and interaction terms from the data.

For ordinal outcomes, we adopt the same strategy as in the BART approach: fitting a separate MARS model for each cumulative level \( k = 1, \ldots, K \), estimating \( E(Y_{kt} \mid \boldsymbol H_t, A_{mt} = 1) \) for each cumulative probability. This aligns with the cumulative link framework described in Section \ref{cee}. The MARS models are fitted using the subset of observations where \( A_{mt} = 1 \), and predictions are obtained by evaluating the fitted basis expansion with \( A_{mt} \) fixed to 1.

We implement the MARS model using the \texttt{earth} package in R \citep{Milborrow_etal_2024}, which provides an efficient implementation of the MARS algorithm with comprehensive functionality. Default hyperparameters are used unless sensitivity analyses suggest otherwise. The maximum interaction degree is set to \( R_{\max} = 3 \) to allow for three-way interactions while maintaining interpretability, and the penalty parameter is chosen via the GCV criterion. Continuous covariates are standardised prior to fitting to ensure numerical stability.

Compared to parametric approaches such as logistic regression, MARS offers several advantages: it automatically handles nonlinearities and interactions, performs variable selection, and requires no manual specification of basis functions. Unlike BART, MARS is deterministic (conditional on tuning parameters) and computationally less expensive, making it attractive for large datasets or simulation studies where repeated fitting is required. However, MARS is generally less flexible than BART in capturing highly complex interaction structures, as it relies on a piecewise linear basis expansion with a limited number of knots and interactions.

The primary limitation of MARS is its sensitivity to the choice of tuning parameters, such as the maximum interaction degree and the penalty parameter. The GCV criterion provides a data-driven approach to selection, but may not always yield optimal performance in small samples or highly noisy settings. Additionally, MARS does not provide a natural quantification of uncertainty, unlike BART's full posterior distributions. However, because the proposed estimator is robust to misspecification of the nuisance model. 
The consistency of the causal-effect estimator does not require correct nuisance-model specification; however, nuisance-estimation accuracy may affect efficiency, finite-sample variability, and numerical stability.
MARS serves as a flexible and computationally efficient alternative to BART for estimating the nuisance component. The EMEE-BART method is discussed separately in Appendix \ref{bart}.

\section*{Appendix E. Additional Data Analysis Results}\label{add_analysis}  
This section provides supplementary results for both the EMEE and EMEE-ML methods presented in Section \ref{appl}, including analyzes under different machine learning approaches for the EMEE-ML method ( Table \ref{Table: ST3}) and across different ordinal outcome levels for the EMEE method ( Tables \ref{Table: ST1} and \ref{Table: ST2}).

\begin{table}[h]
\centering
\caption{
Causal Effect of Text Messages on Mood Rating estimation under the EMEE method with the M1 model and the ordinal outcomes with different cut points, where
AP=Accumulating Positives, BM=Building Matery, DT=Distress Tolerance, HT=Helpful Thinking, IE=Interpersonal Effectiveness, PS=PLEASE Skills,
C1=Morning sent to poor/fair health, C2=Time(12-15pm), C3=Time(15-18pm), C4=Health(Good or better)
}
\label{Table: ST1}
\scriptsize
\begin{tabular}{rllrrrrrrrrrrrrrrr}
   \hline
 Message & Context & Est  & SE & P       & Est     & SE     & P       & Est      & SE      & P       & Est     & SE     & P & Est     & SE     & P  \\ 
 ~ &  & \multicolumn{3}{c}{EMEE cut points 2-9} & \multicolumn{3}{c}{EMEE cut point 2} & \multicolumn{3}{c}{EMEE cut point 3}  & \multicolumn{3}{c}{EMEE cut point 4} & \multicolumn{3}{c}{EMEE cut point 5} \\
  \hline		
    AP & C1 & 0.058 & 0.031 & 0.058 & 0.009 & 0.018 & 0.608 & 0.001 & 0.022 & 0.947 & 0.023 & 0.027 & 0.386 & 0.026 & 0.038 & 0.500 \\ 
        ~ & C2 & -0.016 & 0.025 & 0.513 & 0.007 & 0.012 & 0.561 & 0.029 & 0.016 & 0.075 & 0.027 & 0.023 & 0.233 & 0.013 & 0.033 & 0.695 \\ 
        ~ & C3 & -0.057 & 0.027 & 0.033 & -0.014 & 0.011 & 0.229 & -0.003 & 0.018 & 0.865 & -0.012 & 0.025 & 0.627 & -0.012 & 0.031 & 0.707 \\ 
        ~ & C4 & -0.038 & 0.028 & 0.176 & -0.010 & 0.017 & 0.556 & -0.013 & 0.020 & 0.515 & -0.028 & 0.024 & 0.237 & -0.046 & 0.037 & 0.213 \\
        BM & C1 & 0.080 & 0.029 & 0.007 & 0.023 & 0.016 & 0.153 & 0.020 & 0.021 & 0.339 & 0.061 & 0.028 & 0.033 & 0.074 & 0.038 & 0.052 \\ 
        ~ & C2 & -0.016 & 0.025 & 0.525 & 0.000 & 0.010 & 0.991 & 0.026 & 0.017 & 0.123 & -0.001 & 0.023 & 0.973 & 0.016 & 0.031 & 0.592 \\ 
        ~ & C3 & -0.016 & 0.025 & 0.521 & -0.017 & 0.013 & 0.174 & -0.004 & 0.018 & 0.843 & -0.014 & 0.024 & 0.571 & -0.014 & 0.031 & 0.653 \\ 
        ~ & C4 & -0.082 & 0.029 & 0.005 & -0.021 & 0.016 & 0.186 & -0.027 & 0.022 & 0.216 & -0.063 & 0.028 & 0.027 & -0.086 & 0.038 & 0.025 \\ 
        DT & C1 & 0.049 & 0.029 & 0.095 & 0.018 & 0.011 & 0.122 & -0.006 & 0.018 & 0.751 & 0.019 & 0.026 & 0.463 & 0.024 & 0.041 & 0.567 \\ 
        ~ & C2 & -0.003 & 0.026 & 0.910 & -0.002 & 0.011 & 0.843 & 0.026 & 0.020 & 0.181 & 0.031 & 0.024 & 0.210 & 0.052 & 0.031 & 0.095 \\ 
        ~ & C3 & -0.036 & 0.027 & 0.179 & -0.009 & 0.010 & 0.394 & 0.006 & 0.017 & 0.738 & -0.004 & 0.026 & 0.884 & -0.012 & 0.035 & 0.731 \\ 
        ~ & C4 & -0.041 & 0.028 & 0.142 & -0.015 & 0.013 & 0.246 & -0.010 & 0.017 & 0.558 & -0.031 & 0.025 & 0.224 & -0.059 & 0.039 & 0.137 \\ 
        HT & C1 & 0.037 & 0.030 & 0.220 & 0.000 & 0.015 & 0.985 & 0.018 & 0.019 & 0.343 & 0.016 & 0.028 & 0.571 & 0.022 & 0.042 & 0.601 \\ 
        ~ & C2 & 0.008 & 0.025 & 0.746 & 0.007 & 0.012 & 0.555 & 0.010 & 0.016 & 0.538 & 0.009 & 0.023 & 0.714 & 0.037 & 0.032 & 0.249 \\ 
        ~ & C3 & -0.028 & 0.026 & 0.290 & -0.007 & 0.014 & 0.632 & -0.013 & 0.018 & 0.470 & 0.000 & 0.024 & 0.998 & 0.010 & 0.028 & 0.722 \\ 
        ~ & C4 & -0.027 & 0.029 & 0.345 & -0.002 & 0.015 & 0.880 & -0.008 & 0.019 & 0.653 & -0.012 & 0.027 & 0.658 & -0.047 & 0.040 & 0.240 \\ 
        IE & C1 & 0.085 & 0.030 & 0.004 & 0.009 & 0.013 & 0.481 & 0.018 & 0.018 & 0.315 & 0.063 & 0.026 & 0.016 & 0.047 & 0.043 & 0.282 \\ 
        ~ & C2 & -0.024 & 0.025 & 0.333 & 0.014 & 0.011 & 0.212 & 0.024 & 0.018 & 0.182 & 0.001 & 0.024 & 0.982 & 0.016 & 0.032 & 0.622 \\ 
        ~ & C3 & -0.041 & 0.026 & 0.112 & -0.006 & 0.010 & 0.558 & 0.000 & 0.019 & 0.995 & -0.027 & 0.024 & 0.251 & -0.019 & 0.031 & 0.553 \\ 
        ~ & C4 & -0.073 & 0.028 & 0.010 & -0.011 & 0.014 & 0.422 & -0.028 & 0.017 & 0.106 & -0.052 & 0.024 & 0.028 & -0.069 & 0.040 & 0.089 \\ 
        PS & C1 & 0.031 & 0.028 & 0.257 & 0.004 & 0.011 & 0.728 & 0.003 & 0.016 & 0.843 & 0.028 & 0.028 & 0.330 & 0.025 & 0.044 & 0.564 \\ 
        ~ & C2 & -0.016 & 0.025 & 0.521 & 0.007 & 0.011 & 0.525 & 0.012 & 0.016 & 0.461 & 0.000 & 0.024 & 0.998 & 0.017 & 0.029 & 0.570 \\ 
        ~ & C3 & -0.055 & 0.026 & 0.035 & -0.026 & 0.011 & 0.019 & -0.031 & 0.018 & 0.079 & -0.031 & 0.025 & 0.217 & -0.038 & 0.032 & 0.237 \\ 
        ~ & C4 & -0.011 & 0.026 & 0.659 & 0.002 & 0.010 & 0.829 & 0.005 & 0.016 & 0.754 & -0.016 & 0.026 & 0.524 & -0.018 & 0.041 & 0.661\\
     \hline
\end{tabular}
\end{table}

\begin{table}[h]
\centering
\caption{
Causal Effect of Text Messages on Mood Rating estimation under the EMEE method with the M1 model, the ordinal outcomes with different cut points, where
AP=Accumulating Positives, BM=Building Matery, DT=Distress Tolerance, HT=Helpful Thinking, IE=Interpersonal Effectiveness, PS=PLEASE Skills,
C1=Morning sent to poor/fair health, C2=Time(12-15pm), C3=Time(15-18pm), C4=Health(Good or better)
}
\label{Table: ST2}
\scriptsize
\begin{tabular}{rllrrrrrrrrrrrrrrr}
   \hline
 Message & Context & Est & SE & P & Est & SE & P & Est & SE & P & Est & SE & P & Est & SE & P  \\ 
 ~ &  & \multicolumn{3}{c}{EMEE cut points 2-9} & \multicolumn{3}{c}{EMEE cut point 6} & \multicolumn{3}{c}{EMEE cut point 7}  & \multicolumn{3}{c}{EMEE cut point 8} & \multicolumn{3}{c}{EMEE cut point 9} \\
  \hline		
AP & C1 & 0.058 & 0.031 & 0.058 & 0.050 & 0.055 & 0.366 & 0.187 & 0.081 & 0.021 & 0.389 & 0.150 & 0.010 & 0.562 & 0.315 & 0.075 \\ 
        ~ & C2 & -0.016 & 0.025 & 0.513 & -0.010 & 0.048 & 0.841 & -0.101 & 0.068 & 0.138 & -0.289 & 0.129 & 0.025 & -0.285 & 0.206 & 0.167 \\ 
        ~ & C3 & -0.057 & 0.027 & 0.033 & -0.041 & 0.049 & 0.398 & -0.194 & 0.072 & 0.007 & -0.341 & 0.123 & 0.006 & -0.527 & 0.266 & 0.048 \\ 
        ~ & C4 & -0.038 & 0.028 & 0.176 & -0.056 & 0.051 & 0.268 & -0.112 & 0.078 & 0.152 & -0.082 & 0.135 & 0.545 & -0.265 & 0.281 & 0.345 \\ 
        BM & C1 & 0.080 & 0.029 & 0.007 & 0.086 & 0.055 & 0.118 & 0.219 & 0.081 & 0.007 & 0.318 & 0.144 & 0.027 & 0.387 & 0.255 & 0.130 \\ 
        ~ & C2 & -0.016 & 0.025 & 0.525 & -0.021 & 0.046 & 0.656 & -0.064 & 0.073 & 0.375 & -0.231 & 0.129 & 0.074 & -0.200 & 0.241 & 0.407 \\ 
        ~ & C3 & -0.016 & 0.025 & 0.521 & -0.009 & 0.047 & 0.840 & -0.022 & 0.067 & 0.746 & -0.062 & 0.120 & 0.607 & -0.177 & 0.261 & 0.498 \\ 
        ~ & C4 & -0.082 & 0.029 & 0.005 & -0.100 & 0.053 & 0.059 & -0.221 & 0.076 & 0.004 & -0.235 & 0.128 & 0.066 & -0.388 & 0.228 & 0.088 \\ 
        DT & C1 & 0.049 & 0.029 & 0.095 & 0.074 & 0.059 & 0.212 & 0.179 & 0.091 & 0.049 & 0.277 & 0.139 & 0.047 & 0.194 & 0.281 & 0.490 \\ 
        ~ & C2 & -0.003 & 0.026 & 0.910 & -0.010 & 0.045 & 0.815 & -0.095 & 0.070 & 0.176 & -0.188 & 0.132 & 0.153 & -0.150 & 0.253 & 0.554 \\ 
        ~ & C3 & -0.036 & 0.027 & 0.179 & -0.073 & 0.049 & 0.134 & -0.121 & 0.072 & 0.094 & -0.198 & 0.128 & 0.124 & -0.178 & 0.242 & 0.462 \\ 
        ~ & C4 & -0.041 & 0.028 & 0.142 & -0.061 & 0.057 & 0.287 & -0.125 & 0.084 & 0.138 & -0.107 & 0.118 & 0.362 & -0.012 & 0.227 & 0.958 \\ 
        HT & C1 & 0.037 & 0.030 & 0.220 & 0.022 & 0.055 & 0.685 & 0.092 & 0.081 & 0.256 & 0.228 & 0.161 & 0.156 & 0.564 & 0.277 & 0.042 \\ 
        ~ & C2 & 0.008 & 0.025 & 0.746 & 0.010 & 0.042 & 0.811 & -0.002 & 0.068 & 0.976 & -0.095 & 0.121 & 0.435 & -0.023 & 0.228 & 0.919 \\ 
        ~ & C3 & -0.028 & 0.026 & 0.290 & -0.002 & 0.045 & 0.967 & -0.080 & 0.069 & 0.244 & -0.246 & 0.120 & 0.040 & -0.415 & 0.270 & 0.124 \\ 
        ~ & C4 & -0.027 & 0.029 & 0.345 & -0.026 & 0.052 & 0.624 & -0.038 & 0.077 & 0.621 & -0.051 & 0.147 & 0.727 & -0.612 & 0.255 & 0.016 \\ 
        IE & C1 & 0.085 & 0.030 & 0.004 & 0.097 & 0.054 & 0.073 & 0.266 & 0.089 & 0.003 & 0.366 & 0.140 & 0.009 & 0.648 & 0.265 & 0.015 \\ 
        ~ & C2 & -0.024 & 0.025 & 0.333 & 0.009 & 0.042 & 0.833 & -0.137 & 0.067 & 0.041 & -0.349 & 0.130 & 0.007 & -0.314 & 0.240 & 0.191 \\ 
        ~ & C3 & -0.041 & 0.026 & 0.112 & -0.039 & 0.047 & 0.407 & -0.120 & 0.067 & 0.072 & -0.204 & 0.122 & 0.096 & -0.358 & 0.256 & 0.161 \\ 
        ~ & C4 & -0.073 & 0.028 & 0.010 & -0.112 & 0.052 & 0.031 & -0.194 & 0.085 & 0.022 & -0.174 & 0.121 & 0.151 & -0.486 & 0.253 & 0.055 \\ 
        PS & C1 & 0.031 & 0.028 & 0.257 & 0.061 & 0.053 & 0.245 & 0.138 & 0.080 & 0.083 & 0.012 & 0.155 & 0.940 & -0.191 & 0.298 & 0.522 \\ 
        ~ & C2 & -0.016 & 0.025 & 0.521 & -0.008 & 0.045 & 0.867 & -0.084 & 0.070 & 0.232 & -0.225 & 0.130 & 0.084 & -0.200 & 0.249 & 0.422 \\ 
        ~ & C3 & -0.055 & 0.026 & 0.035 & -0.075 & 0.049 & 0.121 & -0.138 & 0.070 & 0.049 & -0.129 & 0.125 & 0.303 & -0.264 & 0.276 & 0.340 \\ 
        ~ & C4 & -0.011 & 0.026 & 0.659 & -0.050 & 0.050 & 0.314 & -0.074 & 0.076 & 0.328 & 0.125 & 0.137 & 0.360 & 0.252 & 0.280 & 0.367 \\    
     \hline
\end{tabular}
\end{table}

\begin{table}[h]
\centering
\caption{
Causal Effect of Text Messages on Mood Rating estimation under the EMEE-ML methods, the ordinal outcome of cut points at 7 and 8, where
AP=Accumulating Positives, BM=Building Matery, DT=Distress Tolerance, HT=Helpful Thinking, IE=Interpersonal Effectiveness, PS=PLEASE Skills,
C1=Morning sent to poor/fair health, C2=Time(12-15pm), C3=Time(15-18pm), C4=Health(Good or better)
}
\label{Table: ST3}
\scriptsize
\begin{tabular}{rllrrrrrrrrrrrr}
   \hline
 Message & Context & Est      & SE     & P       & Est     & SE     & P       & Est     & SE     & P & Est     & SE     & P  \\ 
 ~ &  & \multicolumn{3}{c}{EMEE-BART M1} & \multicolumn{3}{c}{EMEE-BART M2} & \multicolumn{3}{c}{EMEE-GLM M1}  & \multicolumn{3}{c}{EMEE-GLMNET M1} \\
  \hline		
        AP & C1 & 0.247 & 0.092 & 0.007 & 0.227 & 0.089 & 0.011 & 0.251 & 0.092 & 0.006 & 0.240 & 0.092 & 0.009 \\ 
        ~ & C2 & -0.160 & 0.079 & 0.042 & -0.168 & 0.076 & 0.027 & -0.166 & 0.079 & 0.036 & -0.163 & 0.079 & 0.038 \\ 
        ~ & C3 & -0.243 & 0.079 & 0.002 & -0.242 & 0.076 & 0.001 & -0.244 & 0.079 & 0.002 & -0.247 & 0.079 & 0.002 \\ 
        ~ & C4 & -0.094 & 0.088 & 0.287 & -0.076 & 0.085 & 0.373 & -0.095 & 0.088 & 0.280 & -0.089 & 0.088 & 0.316 \\ 
        BM & C1 & 0.243 & 0.092 & 0.008 & 0.219 & 0.088 & 0.013 & 0.249 & 0.092 & 0.007 & 0.237 & 0.092 & 0.010 \\ 
        ~ & C2 & -0.119 & 0.080 & 0.137 & -0.106 & 0.077 & 0.168 & -0.118 & 0.080 & 0.140 & -0.111 & 0.080 & 0.164 \\ 
        ~ & C3 & -0.038 & 0.078 & 0.629 & -0.025 & 0.075 & 0.739 & -0.033 & 0.078 & 0.674 & -0.029 & 0.078 & 0.704 \\ 
        ~ & C4 & -0.215 & 0.086 & 0.012 & -0.203 & 0.082 & 0.014 & -0.223 & 0.086 & 0.010 & -0.219 & 0.086 & 0.011 \\ 
        DT & C1 & 0.194 & 0.094 & 0.038 & 0.189 & 0.091 & 0.037 & 0.210 & 0.094 & 0.026 & 0.201 & 0.094 & 0.032 \\ 
        ~ & C2 & -0.119 & 0.079 & 0.136 & -0.126 & 0.077 & 0.102 & -0.125 & 0.080 & 0.117 & -0.124 & 0.079 & 0.117 \\ 
        ~ & C3 & -0.144 & 0.078 & 0.064 & -0.139 & 0.075 & 0.063 & -0.145 & 0.078 & 0.063 & -0.152 & 0.077 & 0.049 \\ 
        ~ & C4 & -0.105 & 0.086 & 0.224 & -0.100 & 0.083 & 0.232 & -0.119 & 0.087 & 0.171 & -0.114 & 0.086 & 0.187 \\ 
        HT & C1 & 0.127 & 0.096 & 0.186 & 0.116 & 0.092 & 0.209 & 0.135 & 0.096 & 0.159 & 0.138 & 0.095 & 0.148 \\ 
        ~ & C2 & -0.030 & 0.078 & 0.704 & -0.023 & 0.076 & 0.757 & -0.034 & 0.078 & 0.664 & -0.036 & 0.078 & 0.645 \\ 
        ~ & C3 & -0.134 & 0.078 & 0.088 & -0.136 & 0.076 & 0.072 & -0.136 & 0.079 & 0.083 & -0.144 & 0.078 & 0.065 \\ 
        ~ & C4 & -0.035 & 0.089 & 0.698 & -0.021 & 0.086 & 0.809 & -0.040 & 0.089 & 0.654 & -0.042 & 0.089 & 0.641 \\ 
        IE & C1 & 0.301 & 0.090 & 0.001 & 0.287 & 0.087 & 0.001 & 0.300 & 0.090 & 0.001 & 0.295 & 0.090 & 0.001 \\ 
        ~ & C2 & -0.207 & 0.079 & 0.009 & -0.195 & 0.076 & 0.010 & -0.209 & 0.079 & 0.008 & -0.200 & 0.079 & 0.011 \\ 
        ~ & C3 & -0.150 & 0.076 & 0.049 & -0.144 & 0.073 & 0.050 & -0.150 & 0.076 & 0.050 & -0.144 & 0.076 & 0.058 \\ 
        ~ & C4 & -0.187 & 0.085 & 0.027 & -0.183 & 0.082 & 0.026 & -0.186 & 0.085 & 0.029 & -0.191 & 0.085 & 0.025 \\ 
        PS & C1 & 0.097 & 0.095 & 0.306 & 0.084 & 0.091 & 0.354 & 0.103 & 0.095 & 0.278 & 0.097 & 0.094 & 0.305 \\ 
        ~ & C2 & -0.129 & 0.078 & 0.100 & -0.128 & 0.075 & 0.089 & -0.131 & 0.078 & 0.095 & -0.130 & 0.078 & 0.097 \\ 
        ~ & C3 & -0.131 & 0.078 & 0.095 & -0.125 & 0.075 & 0.097 & -0.135 & 0.079 & 0.087 & -0.132 & 0.078 & 0.092 \\ 
        ~ & C4 & -0.010 & 0.088 & 0.909 & -0.002 & 0.084 & 0.982 & -0.013 & 0.088 & 0.878 & -0.015 & 0.088 & 0.866 \\    
     \hline
\end{tabular}
\end{table}

\section*{Appendix F. Normality Check of Simulation Study}  
\begin{figure}
\begin{center}
\begin{tabular}{cc}
 \includegraphics[height=3.0cm, width=5cm]{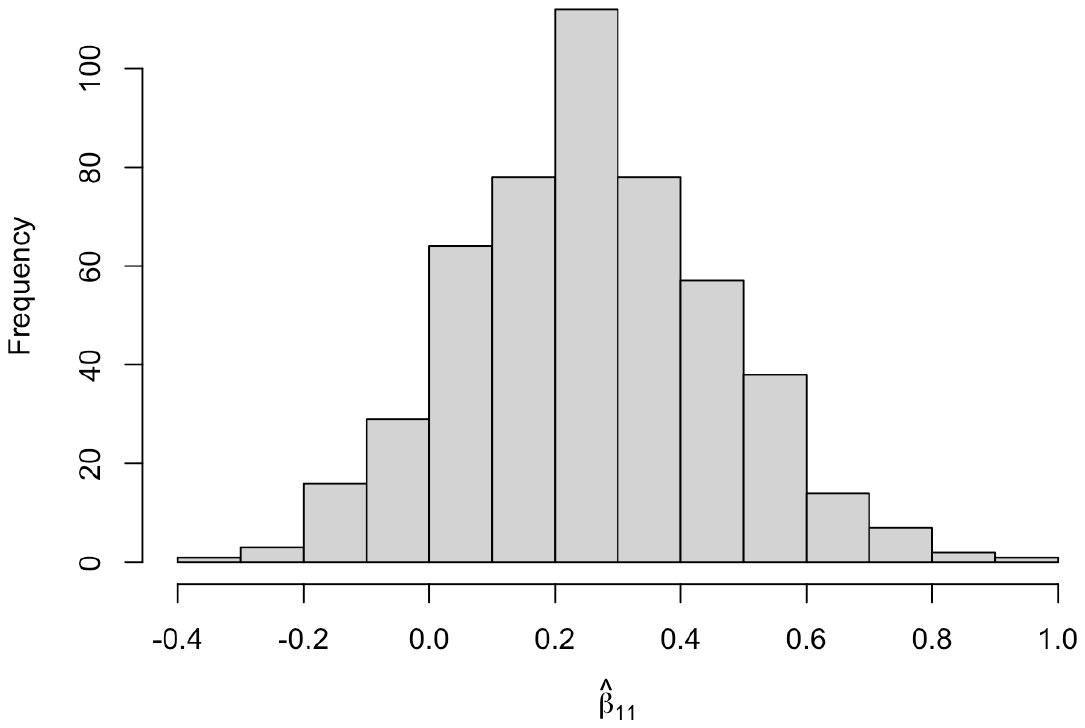} & \includegraphics[height=3.0cm, width=5cm]{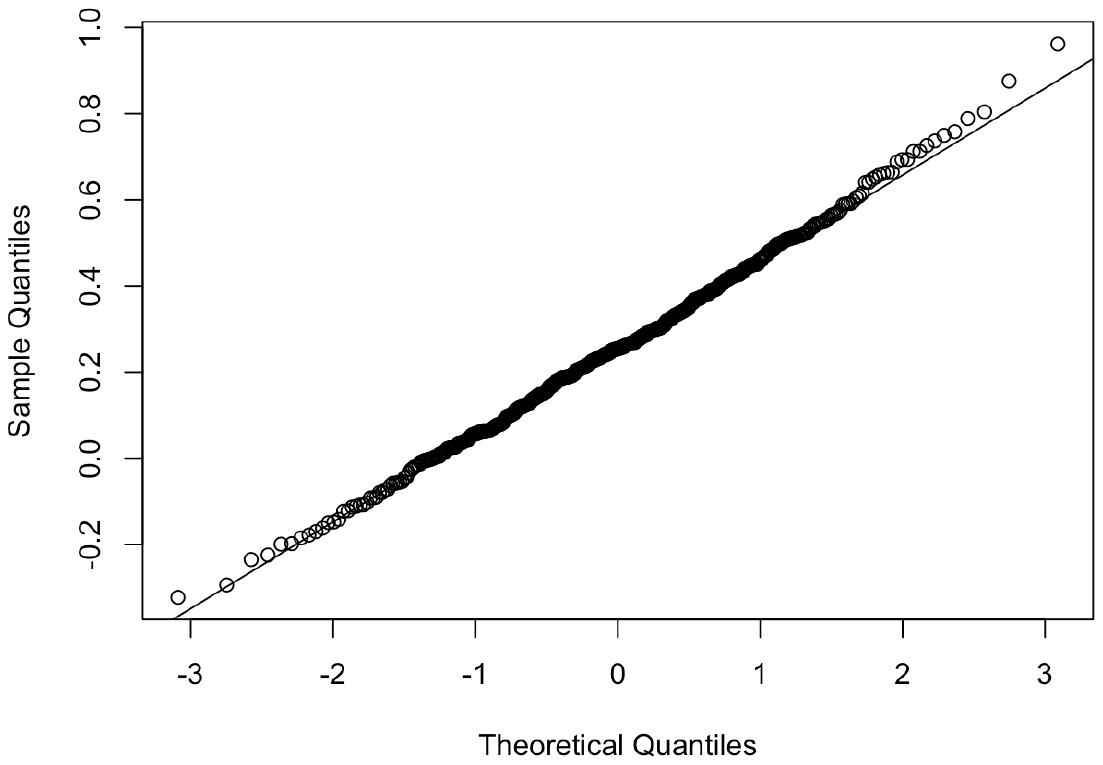}\\
  a) Histogram for $\hat{\beta}_{11}$ & b) Q-Q plot for $\hat{\beta}_{11}$ \\
  \includegraphics[height=3.0cm, width=5cm]{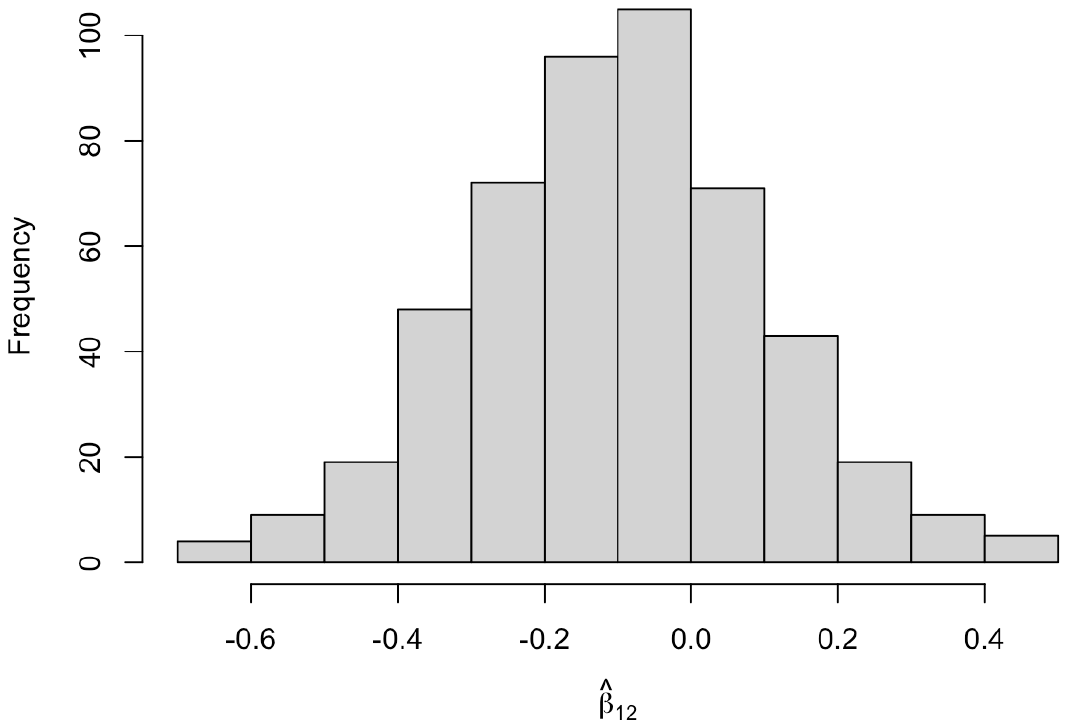} & \includegraphics[height=3.0cm, width=5cm]{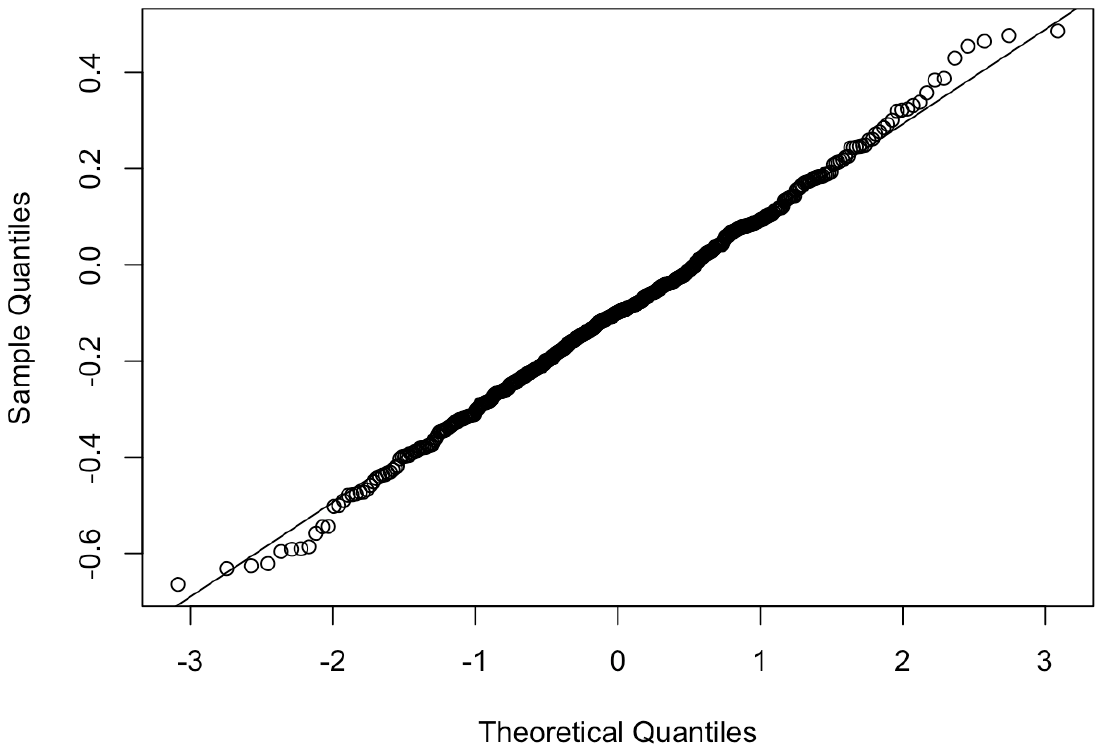}\\
   c) Histogram for $\hat{\beta}_{12}$ & d) Q-Q plot for $\hat{\beta}_{12}$ \\
    \includegraphics[height=3.0cm, width=5cm]{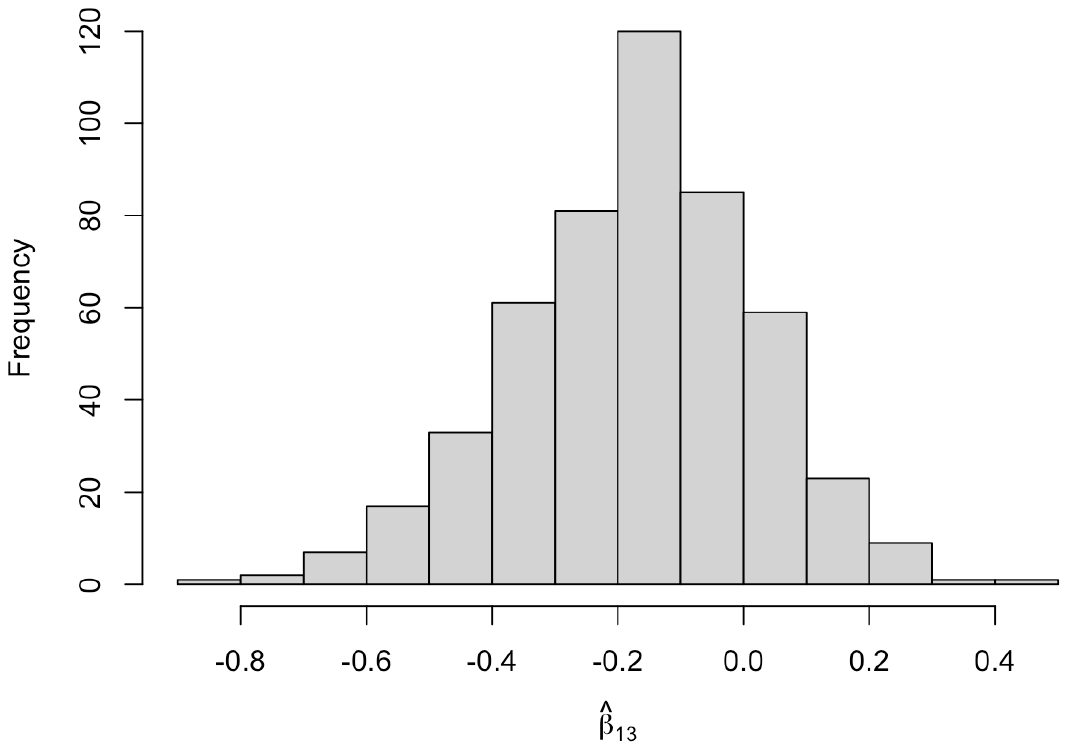} & \includegraphics[height=3.0cm, width=5cm]{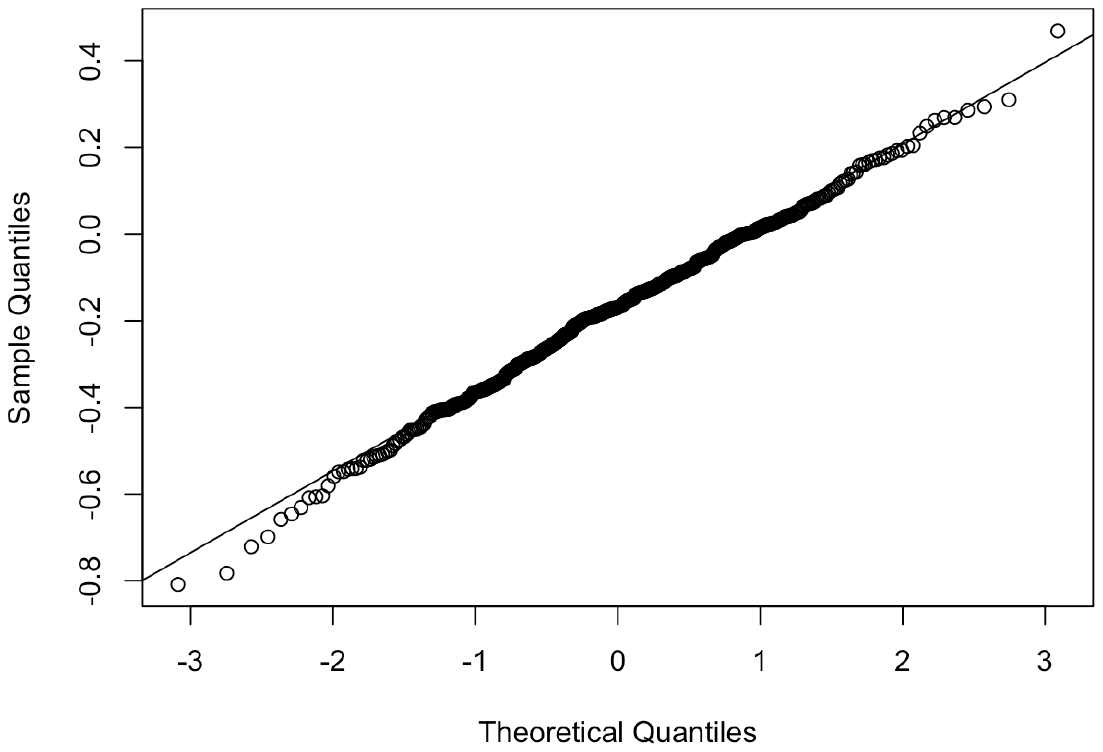}\\
   e) Histogram for $\hat{\beta}_{13}$ & f) Q-Q plot for $\hat{\beta}_{13}$ \\
    \includegraphics[height=3.0cm, width=5cm]{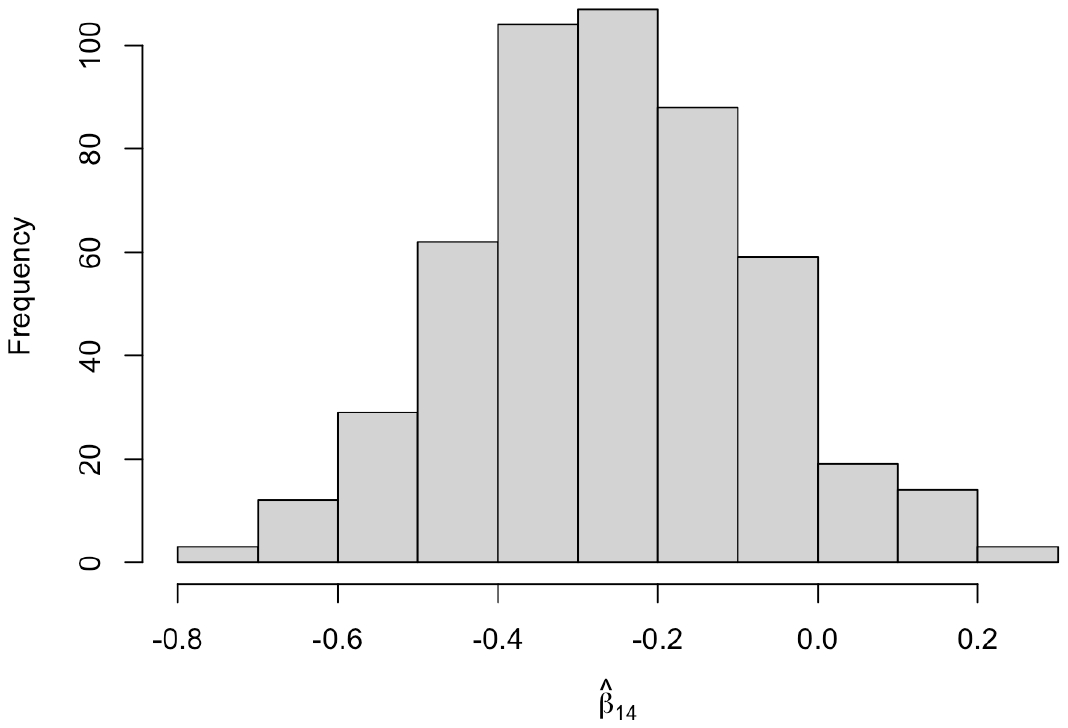} & \includegraphics[height=3.0cm, width=5cm]{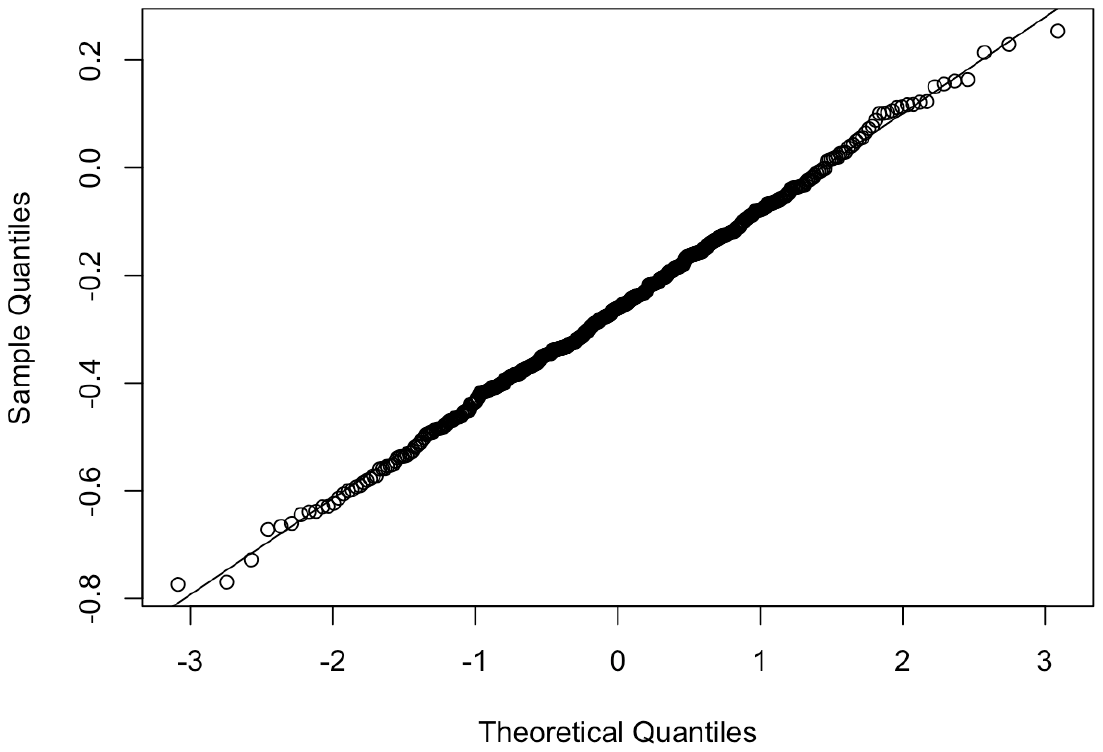}\\
   g) Histogram for $\hat{\beta}_{14}$ & h) Q-Q plot for $\hat{\beta}_{14}$ \\
\end{tabular}
\end{center}
\caption{Histogram and Q-Q plot for $\hat{\boldsymbol\beta}_1$=($\hat{\beta}_{11}$, $\hat{\beta}_{12}$, $\hat{\beta}_{13}$, $\hat{\beta}_{14}$)$^{\top}$ based on 500 Monte Carlo samples with $N=50$ and $T=60$ under EMEE-MARS M2}
\label{hist_qq_beta}
\end{figure}

This section provides normality distribution check, on the EMEE-MARS estimator, under Model M2 with $N=50$ and $T=60$, from Table \ref{Table: T3}, in Section \ref{sim} via the histogram and Q--Q plots in  Figure \ref{hist_qq_beta}.


\end{document}